# Electromagnetic Sensing of Soil Moisture and Salinity for Precision Agriculture: A Review of Principles, Models, Sensors, and Future Directions

J. Jafaryahya[1], R. Keshavarz[1], *Senior Member, IEEE,* T. Kikuchi[2], D. W. Lamb [3,4], *Senior Member, IEEE,* and N. Shariati[1], *Senior Member, IEEE*

***Abstract*— Accurate measurement of soil moisture and salinity is essential for agricultural management, hydrology, and environmental monitoring. In-situ electromagnetic measurement approaches based on soil dielectric permittivity and electrical conductivity have emerged as promising non-destructive techniques for soil characterization owing to their capability to provide rapid and reliable measurements. This review first introduces the fundamental electrical properties of soil and examines the effects of moisture and salinity on these properties. It then presents an overview of frequency-domain measurement and spectroscopic analysis of soil electrical responses, followed by a comprehensive review of models developed for estimating soil moisture and salinity using dielectric permittivity and electrical conductivity measurements. The accuracy, applicability, calibration requirements, and limitations of these models under different soil conditions are critically evaluated. Furthermore, the influence of temperature on dielectric permittivity and electrical conductivity is reviewed, with particular emphasis on its implications for calibration, measurement accuracy, and model performance. Finally, in-situ electromagnetic soil sensor architectures and measurement technologies are reviewed, highlighting current challenges and future research directions toward accurate, multi-parameter, and field-deployable soil sensing systems.**

***Index Terms*— Dielectric permittivity, electrical conductivity (EC), soil electrical spectroscopy, volumetric water content (VWC), time domain reflectometry (TDR), Frequency Domain Reflectometry (FDR), soil moisture, soil salinity.**

## I. INTRODUCTION

Accurate measurement and continuous monitoring of soil physical conditions are essential for understanding environmental processes and enabling data-driven decision-making in agriculture, hydrology, and ecosystem management. Among various soil parameters, moisture content and salinity are two critical variables that directly influence water availability, soil health, and agricultural productivity. However, reliable measurement of these parameters remains challenging due to the complex and heterogeneous nature of soil environments, where variations in texture, temperature, and ionic concentration introduce significant effects on sensor responses and measurement accuracy. Therefore, the development of robust, non-destructive, and field-deployable instrumentation systems capable of accurately characterizing soil conditions has become an important research direction in measurement science [1] [2] .

Although remote sensing techniques [3-7] [8] [9] [10] [11] [12] [13] [14] [15] [16] [17] [18] [19] have advanced rapidly in recent years due to their large spatial coverage, non-invasive operation, and increasing data availability, accurate and continuous estimation of soil moisture and salinity at the field scale still largely relies on in-situ sensing approaches [20]. These sensors exploit the electrical and dielectric properties of soil, particularly the real part of dielectric permittivity ($\varepsilon'$) and electrical conductivity (EC), to characterize soil conditions based on their frequency-dependent electromagnetic responses. Such measurements provide valuable information related to soil physical and chemical properties and enable multi-parameter estimation through appropriate calibration models and signal processing techniques [21] [22]. Consequently, electrical and electromagnetic soil sensing approaches have attracted significant attention for the development of reliable measurement systems for moisture and salinity estimation, where sensor design, measurement methodology, calibration strategies, and performance evaluation are critical factors. It should be noted that these sensors do not directly measure water content or salt concentration; instead, they infer these parameters from their influence on the bulk electrical behaviour of soil. Since water molecules and dissolved ions significantly affect dielectric polarization and electrical conduction mechanisms, the resulting electrical responses can be exploited for in-situ estimation of soil moisture and salinity [23] [24] [25] [21] [26] [27].

Technologies such as Time Domain Reflectometry (TDR) [28] [29], Frequency Domain Reflectometry (FDR) [30] [31], and capacitance-based sensors have become the most widely adopted tools for this purpose due to their speed, repeatability, and compatibility with automation systems [32] [33] [34] [35] [29] [36] [37] [38] [39] [40]. These sensors operate based on the principle that variations in soil physical and chemical conditions modify its electrical response to an applied electromagnetic field. In practice, they measure electrical parameters, primarily apparent dielectric permittivity and, in some cases, bulk electrical conductivity, which are subsequently converted through calibration models into estimates of volumetric water content (VWC) and salinity [41]

[1]The authors are with the Radio Frequency and Communication Technologies (RFCT) Research Laboratory, University of Technology Sydney, Ultimo, NSW 2007, Australia (e-mail: javad.jafaryahya@student.uts.edu.au)

[2] NTT DOCOMO BUSINESS, Inc.

[3] Food Agility Cooperative Research Centre, Sydney, NSW 2000, Australia.

[4] Precision Agriculture Research Group, University of New England, NSW 2351, Australia (Adjunct).

[42] [43]. However, these estimations are indirect and strongly influenced by soil texture, temperature, measurement frequency, and ionic concentration. Therefore, the relationship between electrical properties and target variables, such as VWC ($\theta$) and electrical conductivity (EC), is inherently nonlinear and often soil-specific, requiring empirical, semi-empirical, or physics-based calibration models [44]. It should also be noted that, although non-contact electromagnetic techniques such as electromagnetic induction (EMI), which are widely used in precision agriculture, exploit some of the same soil electrical properties, they are generally not classified as probe-based in-situ sensing approaches [45] [46].

The volumetric water content of soils has a strong influence on dielectric permittivity $\varepsilon'$ because water exhibits a much higher dielectric constant ~80 than air ~1 or mineral particles ~3–5 [47]. Consequently, as the amount of water in the pore space increases, the effective permittivity of the soil rises sharply. This correlation enables dielectric-based sensors to estimate VWC with high temporal resolution. The underlying physics is governed by electromagnetic mixing models, in which the soil is treated as a heterogeneous medium composed of air, mineral solids, and water. Classical empirical models, such as the widely used Topp-type formulations [48] [49, 50], establish relationships between $\varepsilon'$ and $\theta$, which are valid for a wide range of soil textures under non-saline conditions [51].

In contrast, soil salinity, expressed in terms of dissolved salts in the pore water, primarily affects the electrical conductivity $\sigma$ or bulk electrical conductivity ($EC_s$) of the soil matrix. When salts dissolve in the soil solution, they release ions that increase the ability of the soil to conduct electric current. Therefore, by measuring $\sigma$, one can infer the concentration of soluble salts, provided that the moisture content is known or controlled. However, because electrical conduction in soils depends simultaneously on both water content and ion concentration, the estimation of salinity requires the decoupling of these two effects, often through joint measurement of $\varepsilon'$ and $\sigma$ [52] [53].

The interaction between permittivity and conductivity complicates independent estimation of moisture and salinity. High salinity increases the conductivity of the soil, which in turn affects the dielectric loss and alters the apparent permittivity measured by sensors. Conversely, increasing moisture enhances ionic mobility, leading to higher conductivity values even without a change in salt concentration. This cross-sensitivity means that relying on a single electrical parameter often leads to inaccurate or biased estimations, especially in saline or clay-rich soils. Hence, the development of dual-parameter sensing models that simultaneously interpret $\varepsilon'$ and $\sigma$ has become a major research direction. Recent advances in electromagnetic soil sensing have introduced frequency-domain and multi-band [54] approaches that characterise both dielectric dispersion and ionic conduction. These methods, combined with advanced calibration models and data-driven algorithms, have improved the ability to estimate soil moisture and salinity across diverse conditions. However, challenges remain in sensor calibration, field-scale variability, and temperature correction [55].

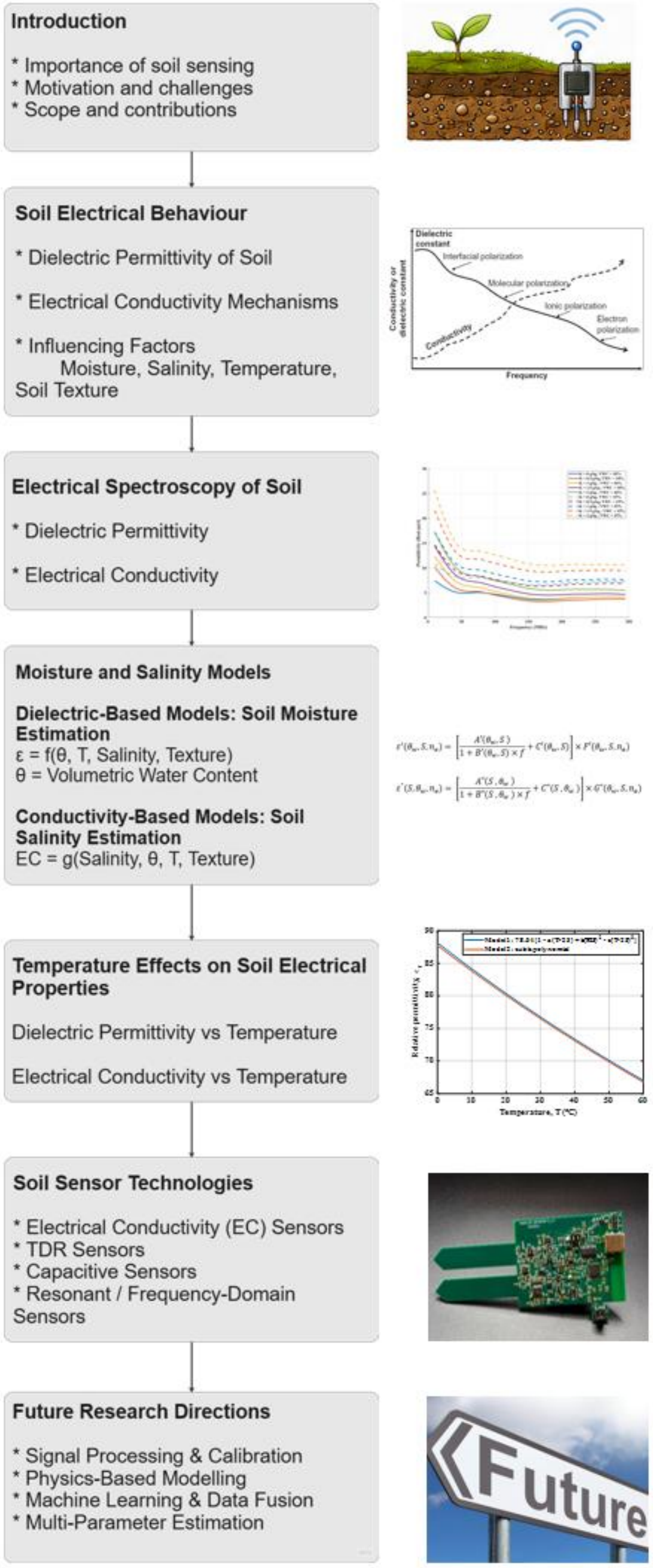

Fig. 1. Conceptual roadmap of the review paper, summarizing the progression from soil electrical fundamentals and spectroscopy to modelling, sensing technologies, data interpretation, and future research directions in in-situ soil sensing systems.

This review begins by examining the fundamental electromagnetic physics governing the two key electrical properties of soil (dielectric permittivity and EC) and establishes the theoretical foundations underlying their behaviour. It then provides a comparative analysis of how these properties evolve across a wide frequency spectrum. Building on this foundation, the paper reviews the principal empirical and theoretical models developed for estimating soil moisture and salinity and evaluates their performance and applicability when implemented within various sensor architectures for agricultural environments. Unlike purely academic reviews, this work adopts an industry-oriented perspective with the primary objective of providing a systematic assessment of existing sensing technologies alongside the physical principles on which they are built. Accordingly, after discussing analytical and empirical relationships that link permittivity and conductivity to soil state variables, the paper examines the corresponding sensor designs that exploit these models. The overall emphasis is on connecting electromagnetic theory with practical sensor development, demonstrating how advances in electromagnetic sensing are driving the next generation of soil moisture and salinity sensing technologies.

This review paper draws on insights from our multi-year, industry-driven R&D program, Sustainable Sensing, Enhanced Connectivity & Data Analytics for Precision Urban and Rural Agriculture, led by the RFCT Lab at the University of Technology Sydney (UTS) in collaboration with NTT Group (Nippon Telegraph and Telephone Corporation) and the Food Agility Cooperative Research Centre (CRC). By integrating fundamental electromagnetic principles with real-world applications, the review provides both a comprehensive overview of the field and practical perspectives informed by industry-led research, technology translation, and commercial deployment.

As illustrated in Fig. 1, the remainder of this review paper is organised as follows. Section II presents the theoretical foundations governing the electrical behaviour of soil, including dielectric response mechanisms and electrical conduction processes. Section III reviews soil electrical spectroscopy, with emphasis on the frequency-dependent variation of dielectric permittivity and electrical conductivity. Section IV reviews the models proposed for predicting soil salinity and moisture using electrical features derived from dielectric permittivity and electrical conductivity. Section V introduces temperature-dependent electrical models and examines how thermal variations influence both dielectric properties and conductivity. Section VI surveys soil sensing technologies that exploit these underlying electrical properties, including conductivity-based and dielectric-based sensing approaches. Section VII discusses potential future research directions, while Section VIII concludes the paper.

## II. Theoretical Foundations of Soil Electrical Behavior

This section establishes the theoretical foundations governing the electrical behaviour of soil, with a structured focus on its two principal electromagnetic properties. First, the dielectric permittivity of soil is examined, including the physical mechanisms governing water–soil interactions, bound and free water dynamics, interfacial polarisation, and frequency-dependent dispersion. This is followed by an analysis of soil EC, where ionic transport in the pore water, surface conduction effects, and their dependence on soil structure and composition are discussed.

### *A. Dielectric Permittivity of Soil*

The dielectric property of soil characterises its ability to store electrical energy when subjected to an external electromagnetic field. In conductors, free electrons move readily under an applied field and neutralise potential differences, whereas dielectrics lack freely mobile charges. Instead, their atomic or molecular dipoles deform or reorient in response to the electric field, a process known as polarisation. This polarisation partially counteracts the applied field and allows the material to store electromagnetic energy within its structure. Dielectric permittivity $\varepsilon$therefore governs the strength of this stored energy and plays a fundamental role in determining electromagnetic behaviour in materials [56].

The absolute permittivity of vacuum is $\varepsilon_0 = 8.854 \times 10^{-12}$ F/m. The ratio $\varepsilon_r = \varepsilon/\varepsilon_0$, known as relative permittivity (dielectric constant), quantifies how much the electric field is reduced inside a material compared to vacuum. In soils, the effective dielectric permittivity arises from the combined contributions of its three primary constituents: air ($\varepsilon_r \approx 1$), mineral solids ($\varepsilon_r \approx 3$–$6$), and water ($\varepsilon_r \approx 80$ at room temperature). As VWC increases, the proportion of high-permittivity water occupying the pore space rises, producing a strong and nonlinear increase in bulk soil permittivity. This contrast provides the physical basis for electromagnetic soil-moisture sensing techniques such as TDR and FDR [57].

However, the dielectric–moisture relationship is governed not only by the volume of water, but also by its physical state within the pore structure. Soil water exists primarily as free water, which behaves similarly to bulk liquid water and contributes strongly to dielectric storage, and bound water, which forms thin adsorption layers around soil particles and exhibits significantly lower permittivity ($\varepsilon \approx 3$–$20$) due to restricted molecular mobility and slower relaxation dynamics. The relative proportions of bound and free water depend strongly on soil texture and clay mineralogy; sandy soils typically contain mostly free water and therefore show stronger dielectric sensitivity, whereas clay-rich soils retain more bound water and exhibit reduced effective permittivity for the same VWC. This behaviour introduces nonlinearity and soil-specific dependence into dielectric–moisture relationships and is a key consideration for accurate dielectric sensing and interpretation. As illustrated in Fig. 2 soil dielectric permittivity is influenced not only by VWC but also by several additional factors, including salinity, temperature, and soil texture. As a result, the measured permittivity represents a composite response of multiple physical processes rather than a function of moisture alone. Among available techniques, TDR sensors provide one of the most reliable and well-established methods for permittivity measurement, owing to their broadband excitation, high temporal resolution, and strong physical linkage between wave propagation velocity and effective dielectric permittivity.

Because polarization needs a finite time to follow an alternating field, soil is a dispersive medium whose permittivity depends on frequency and ionic concentration [58]. Its permittivity is therefore expressed as a complex quantity [30]:

$$\varepsilon^*(f) = \varepsilon'(f) - j\varepsilon''(f) \tag{1}$$

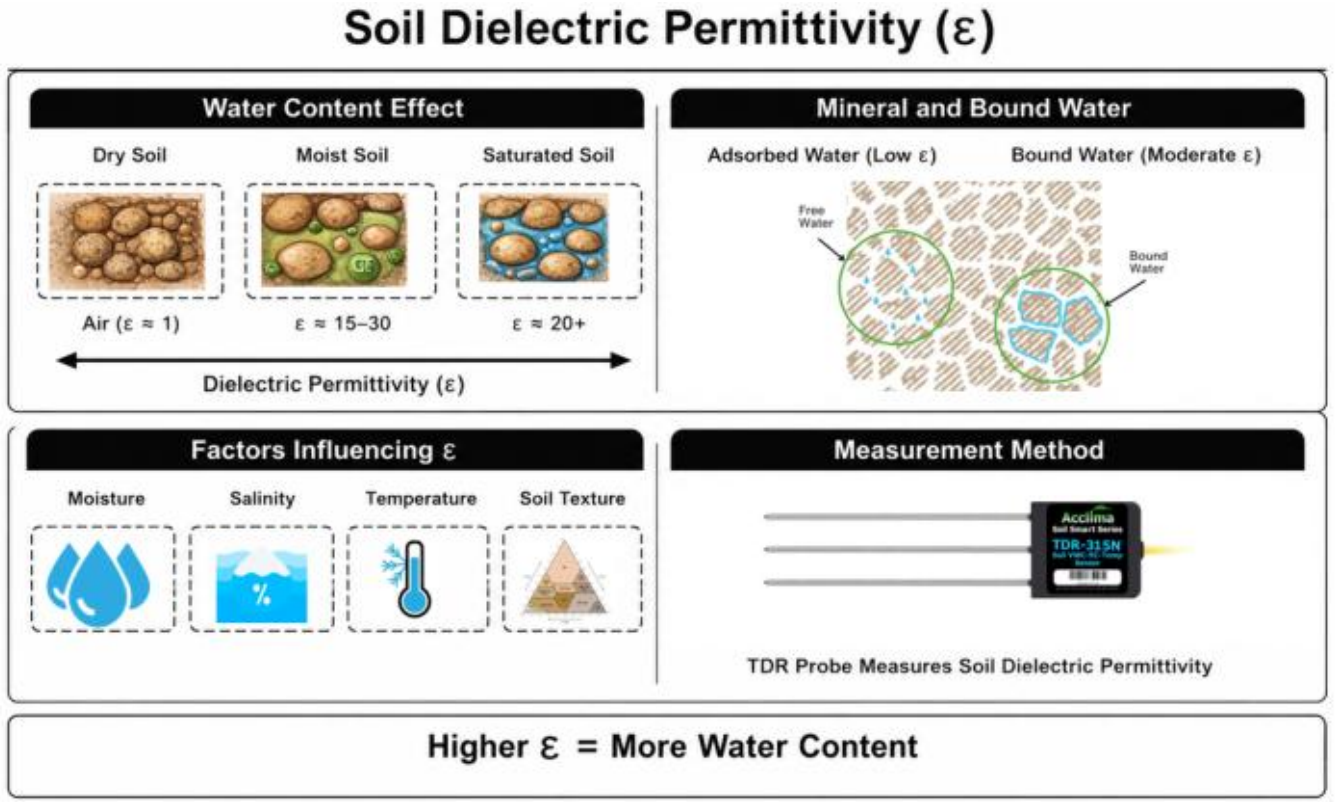

Fig. 2. Soil dielectric permittivity is strongly moisture dependent and exhibits different responses across dry and wet conditions. Additional influencing factors include salinity, temperature, and texture. TDR-based dielectric sensing provides a robust means for quantifying these effects.

where $\varepsilon'$ represents energy storage and $\varepsilon''$ represents energy dissipation. $\varepsilon''$ contains a relaxation loss and a conduction loss, and its ratio to $\varepsilon'$ is the loss tangent (Fig. 3(a)) [30]:

$$tan\delta = \frac{\varepsilon_{rel}{}''(f) + \sigma_b/(\omega\varepsilon_0)}{\varepsilon'(f)} \tag{2}$$

where $\varepsilon_{rel}{}''$ is the relaxation loss, $\sigma_b$ is the bulk (DC) conductivity and $\omega = 2\pi f$. The losses arise from two mechanisms. Ionic conduction dominates at low frequencies, and the delayed reorientation of dipoles (relaxation loss) becomes important at higher frequencies. $\varepsilon'$ is also not independent of conductivity, because in soils the interfacial polarization associated with ionic conduction raises $\varepsilon'$ at low frequencies (Section III-A). The frequency dependence is commonly described by the Debye relaxation model with an added conduction term [30]:

$$\varepsilon^*(f) = \varepsilon_\infty + \frac{\varepsilon_s - \varepsilon_\infty}{1 + \frac{jf}{f_{rel}}} - \frac{j\sigma_b}{2\pi f\varepsilon_0} \tag{3}$$

where $\varepsilon_s$ is the static permittivity, $\varepsilon_\infty$ the high-frequency limit and $f_{rel}$ the characteristic relaxation frequency [59]:

$$f_{rel} = 1/(2\pi\tau) \tag{4}$$

where $\tau$ is the relaxation time. At

$$f = f_{rel}, \quad \varepsilon' = (\varepsilon_s + \varepsilon_\infty)/2 \tag{5}$$

and the relaxation loss reaches its maximum value of $(\varepsilon_s - \varepsilon_\infty)/2$ (Fig. 3(b)-(c)). For free water at 20 °C, $f_{rel} \approx 17$ GHz [60]. Bound water and pore geometry move the relaxation to much lower frequencies [61], whereas dissolved ions mainly add a conduction loss (Eq. (8)). This single-relaxation formulation is a first-order description, and Section III-A examines the multiple mechanisms that shape the soil spectrum.

For saline pore water, the Debye model is extended by replacing the parameters of pure water with those of a salt solution and by adding the conduction term of the dissolved ions [18], [60]:

$$\varepsilon_{sw}(f) = \varepsilon_{sw\infty} + \frac{\varepsilon_{sw0} - \varepsilon_{sw\infty}}{1 + j2\pi f\tau_{sw}} - \frac{j\sigma_{sw}}{2\pi f\varepsilon_0} \tag{6}$$

where $\varepsilon_{sw0}$ and $\varepsilon_{sw\infty}$ are the static and high-frequency permittivities of the salt water, $\tau_{sw}$ is its relaxation time and $\sigma_{sw}$ is its effective conductivity. Separating the real and imaginary parts gives [60]:

$$\varepsilon'_{sw} = \varepsilon_{sw\infty} + \frac{\varepsilon_{sw0} - \varepsilon_{sw\infty}}{1 + (2\pi f\tau_{sw})^2} \tag{7}$$

$$\varepsilon''_{sw} = \frac{2\pi f\tau_{sw}(\varepsilon_{sw0} - \varepsilon_{sw\infty})}{1 + (2\pi f\tau_{sw})^2} + \frac{\sigma_{sw}}{2\pi f\varepsilon_0} \tag{8}$$

Eqs. (7) and (8) show that $\varepsilon'_{sw}$ decreases with frequency through the relaxation term, whereas salinity adds a conduction loss to $\varepsilon''_{sw}$ that increases as frequency decreases. This saline-water formulation provides the pore-water permittivity used in the Dobson mixing model [60], [62].

### *B. Electrical Conduction Mechanisms in Soil*

Electrical conductivity reflects the ability of soil to transmit electrical current under an applied potential difference, and it forms the complementary counterpart to dielectric permittivity in electromagnetic characterisation of soil. While permittivity describes energy storage through polarisation, conductivity quantifies energy dissipation through charge migration.

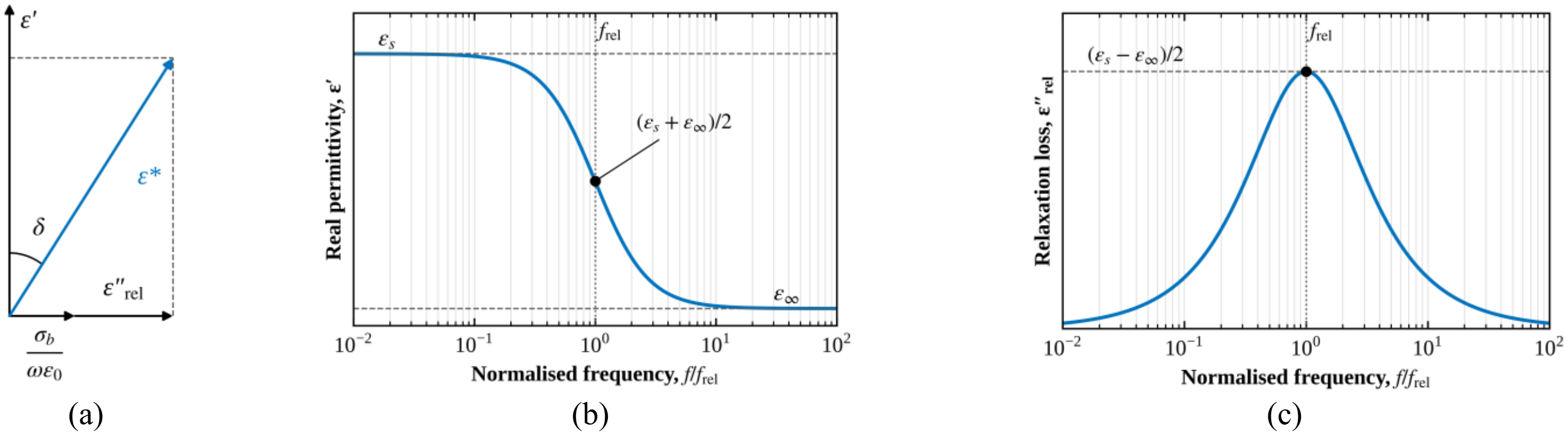

Fig. 3. (a) Complex permittivity in the complex plane: storage $\varepsilon'$, relaxation loss $\varepsilon''_{rel}$ and conduction loss $\sigma_b/(\omega\varepsilon_0)$, whose sum defines the loss angle $\delta$ in (2) [30]. (b), (c) Single-relaxation (Debye) response without conduction: (b) $\varepsilon'$ falls from εs to $\varepsilon_\infty$ and equals $(\varepsilon_s + \varepsilon_\infty)/2$ at $f_{rel}$; (c) $\varepsilon''_{rel}$ peaks at $(\varepsilon_s - \varepsilon_\infty)/2$ at $f_{rel}$.

Fundamentally, soil EC arises from the transport of ionic species within the pore water and, to a lesser extent, electrochemical interactions occurring at soil-mineral interfaces. From an electrical standpoint, conductivity is the reciprocal of resistivity $\rho$, as given in Equation (9) [59]:

$$\sigma = \frac{1}{\rho} \tag{9}$$

It can also be defined in macroscopic form by Ohm’s law, as shown in Equation (10):

$$J = \sigma E \tag{10}$$

where J is current density and E is the applied electric field. Ionic motion within soil pores forms the dominant conduction mechanism, driven by dissolved salts present in the soil solution. Therefore, EC should not be regarded as a fixed material constant but rather as a dynamic property governed by salinity, VWC, pore connectivity, and temperature. As soil dries, the water films required to sustain ionic transport gradually thin and eventually rupture, resulting in a sharp decline in conductivity. Conversely, saturated and saline soils exhibit high conductivity due to the presence of continuous liquid pathways. At the microscopic level, soil EC arises from three concurrent mechanisms: electrolytic conduction through the pore fluid, surface conduction along the diffuse and Stern layers of the electrical double layer (EDL), and electronic conduction within metallic or redox-active minerals such as iron oxides. Electrolytic conduction typically dominates in most mineral soils because hydrated ions in the pore solution possess high mobility. However, in fine-textured, high–surface-area clays, surface conduction can become a major contributor, particularly at low water contents. These EDL-mediated mechanisms explain why clay-rich soils often retain measurable conductivity even under reduced saturation conditions. Beyond these structural and moisture-related effects, soil EC is also strongly controlled by the ionic composition of the pore solution [28].

The ionic composition of the soil pore water exerts a primary and direct influence on EC, as conduction in soils occurs predominantly through solvated ions within the liquid phase. When dissolved salts dissociate, they release charge carriers whose mobility is governed by ionic radius, hydration shell thickness, and temperature. Monovalent ions (e.g., $Na^+$, $K^+$, $Cl^-$) generally contribute more strongly to bulk conductivity than multivalent ions (e.g., $Ca^{2+}$, $Mg^{2+}$) due to their higher mobility and weaker hydration binding, which enables faster migration under an electric field. At elevated ionic concentrations, ion–ion interactions and electrical double-layer (EDL) overlap lead to non-linear conductivity behaviour, causing EC to rise at a rate that is no longer directly proportional to concentration. Furthermore, adsorption of hydrated ions onto clay and organic particle surfaces intensifies surface conduction, particularly in soils with high cation exchange capacity. Consequently, EC in saline or clay-rich soils reflects not merely the total salt mass but the balance of ionic species, their hydration dynamics, and their interaction with mineral surfaces. Changes in bulk density similarly influence EC in nonlinear ways; densification reduces pore volume yet may enhance surface conduction through tighter mineral contact, demonstrating the dual solid–liquid contributions to EC.

Temperature represents another critical factor, as elevated temperatures increase ionic mobility and thus enhance bulk electrical conductivity within the agronomically relevant temperature range. This dependence underlies widely used temperature correction formulas in field EC sensing. Salinity effects are more complex: while conductivity increases monotonically with ionic concentration at low salinity, ion–ion interactions, EDL compression, and limited hydration at high salinity produce nonlinear behaviour that deviates from simple proportional models [28] [48]. A summary of the EC characteristics of soil is shown in Fig. 4.

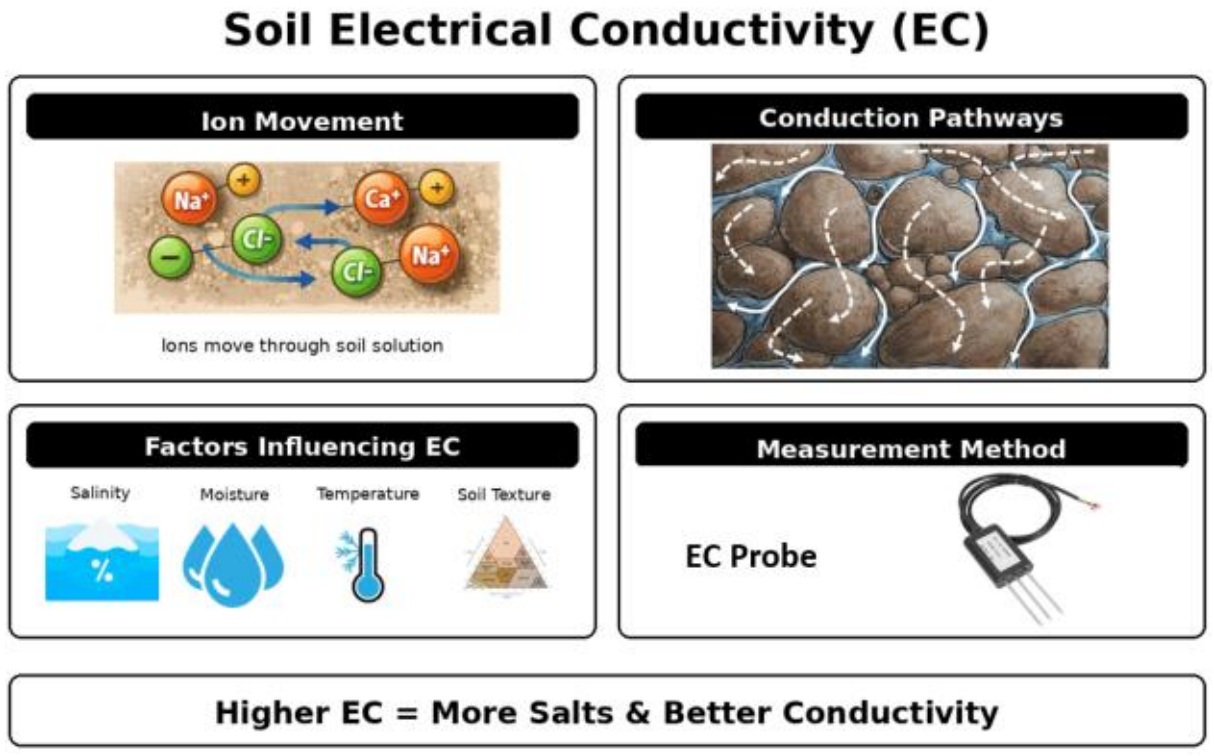

Fig. 4. Soil electrical conductivity is primarily controlled by ionic charge transport and is strongly affected by salinity, water content, temperature, and soil structure. EC sensors provide robust quantitative measurements for characterizing soil salinity and moisture-related processes.

Although the intrinsic DC ionic conductivity $\sigma$ of soil is nearly frequency-independent over a broad range from low frequencies to the MHz region, electromagnetic measurements often exhibit pronounced frequency dispersion. This apparent frequency dependence does not reflect changes in true ionic conduction; rather, it arises from dielectric polarization processes governed by soil heterogeneity and its multiphase structure. At low frequencies (Hz–kHz), conduction is dominated by ion drift within the pore liquid, resulting in an essentially constant EC and attenuation primarily controlled by ohmic losses. As frequency increases into the kHz–MHz range, finite ion response times and interfacial charge accumulation at mineral–fluid boundaries give rise to Maxwell–Wagner polarization and electrical double-layer charging. These mechanisms introduce additional dissipative pathways that manifest as an increase in the imaginary component of the complex permittivity, $\varepsilon''(\omega)$, and are often interpreted as an effective increase in conductivity. At radio frequencies (MHz–GHz), displacement currents and dipolar relaxation mechanisms become increasingly significant, particularly in saline and clay-rich soils where bound-water dynamics further enhance dielectric losses. Consequently, frequency-dependent attenuation in soils is governed primarily by interfacial polarization, dielectric relaxation, and microstructural characteristics, rather than by variations in intrinsic DC conductivity [63]. To describe this behaviour rigorously, soil electrical response is commonly expressed in terms of a complex, frequency-dependent conductivity, given by Equation (11):

$$\sigma^*(\omega) = \sigma'(\omega) + j\,\sigma''(\omega), \tag{11}$$

where $\sigma'(\omega)$ represents conductive energy dissipation and $\sigma''(\omega)$ corresponds to energy storage associated with polarization. This formulation is directly related to the complex dielectric permittivity through Equation (12):

$$\varepsilon^*(\omega) = \varepsilon'(\omega) - \frac{j\,\sigma^*(\omega)}{\omega\varepsilon_0} \tag{12}$$

Dispersion in $\varepsilon''$ therefore appears as frequency dependence in $\sigma^*$. Three models are commonly used to describe this dispersion. The first is the empirical Cole–Cole model, which is widely used in induced-polarization studies and in dielectric modeling [64, 65]:

$$\sigma^*(\omega) = \sigma_\infty \left[1 - \frac{m}{1 + (j\omega\tau)^c}\right], m = 1 - \frac{\sigma_0}{\sigma_\infty} \tag{13}$$

where $\sigma_\infty$ is the high-frequency conductivity, m is the chargeability, $\sigma_0$ is the DC conductivity, $\tau$ is the relaxation time and c is a dispersion exponent. This model captures the increase of $\sigma'$ from $\sigma_0$ towards $\sigma\infty$ with frequency, but its parameters are not uniquely linked to soil properties. The second type comprises physically based models that separate pore-water and surface conduction [41, 63, 66]. In a simplified single-relaxation form:

$$\sigma^*(\omega) = \sigma_w + \frac{\sigma_s j\omega\tau_s}{1 + j\omega\tau_s}, \tag{14}$$

where $\sigma_w$ is the electrolytic conductivity contributed by the pore water, $\sigma_s$ is the Stern-layer conductivity, which contributes fully only at frequencies well above $1/(2\pi\tau_s)$, and $\tau_s$ is its relaxation time. Revil [41] showed that Stern-layer polarization dominates low-frequency dispersion in clay-rich and partially saturated soils. Third, in highly heterogeneous soils with high clay or organic content, the response may follow a power law [67]:

$$\sigma(\omega) = \sigma_0 + A\,\omega^n, 0 < n < 1, \tag{15}$$

which is attributed to restricted ionic mobility, hopping conduction and fractal pore geometry.

## III. ELECTRICAL SPECTROSCOPY OF SOIL

Electrical spectroscopy characterizes the response of soil over a broad range of frequencies. It can therefore separate the mechanisms that a single-frequency measurement combines: conduction in the pore water, polarization at interfaces, and relaxation of bound and free water [51, 59, 68, 69]. This section treats permittivity spectroscopy and EC spectroscopy separately, because they emphasise different physical processes. Fig. 5 illustrates schematically how these mechanisms shape the permittivity and EC spectra [30].

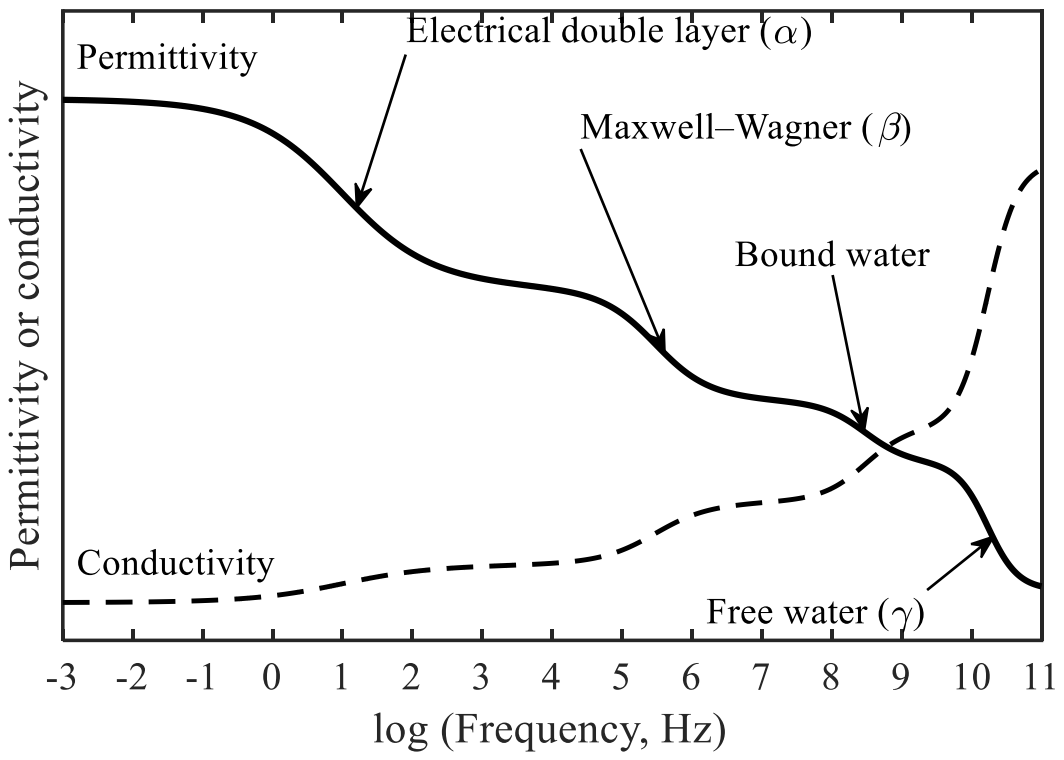

Fig. 5. Schematic frequency dependence of soil permittivity (solid) and conductivity (dashed). Each polarization mechanism lowers the permittivity and raises the conductivity as the frequency passes its relaxation frequency [30], [41].

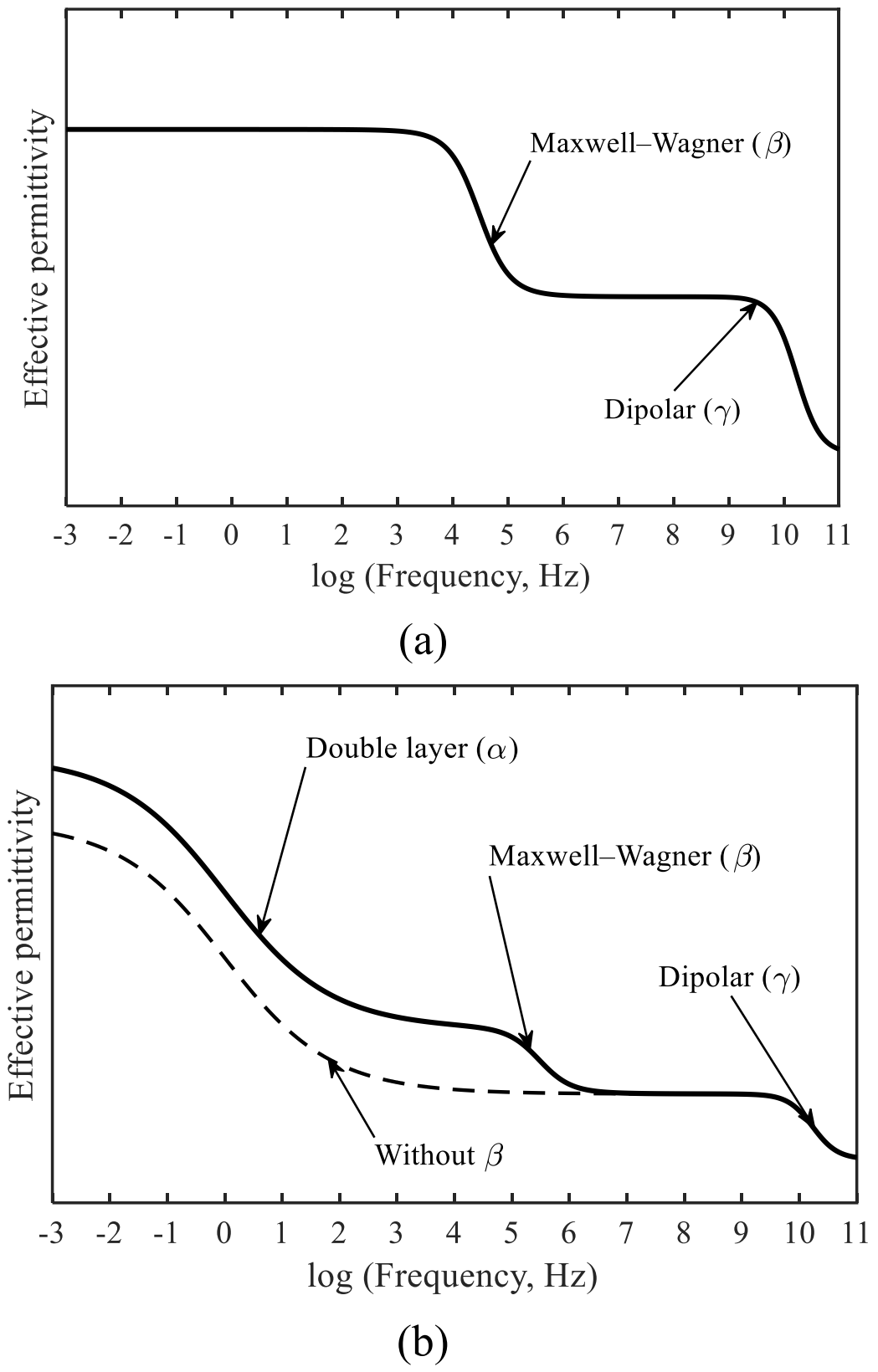

Fig. 6. Schematic of soil dielectric dispersion: (a) classical interpretation with Maxwell–Wagner (β) and dipolar (γ) polarization; (b) interpretation including α-polarization of the electrical double layer, where the dashed curve shows the response without the β contribution [41].

No single model yet describes the complex conductivity and effective permittivity of unsaturated soils consistently from DC to about 10 GHz. Classical interpretations attribute the dispersion to two mechanisms (Fig. 6(a)): Maxwell–Wagner interfacial polarization (β-polarization), caused by contrasts between soil phases, and dipolar relaxation of water molecules (γ-polarization) at microwave frequencies. At high frequencies, predictive models are comparatively well established. They include empirical relationships such as Topp’s equation, volume-averaging models and effective-medium theories [41].

At low frequencies, below about 10 kHz, advances in interfacial electrochemistry have clarified the role of the electrical double layer (α-polarization, Fig. 6(b)) [41, 70-72]. The intermediate range of about 10 kHz–10 MHz remains the least understood. Induced-polarization studies show that double-layer polarization can dominate over a much broader frequency range than previously assumed. Recent analyses attribute the low- to intermediate-frequency response of clay-rich soils to Stern-layer polarization rather than to diffuse-layer or Maxwell–Wagner mechanisms. This interpretation can reconcile the observed dispersion from millihertz to gigahertz without the non-physical parameter tuning that earlier models required [72].

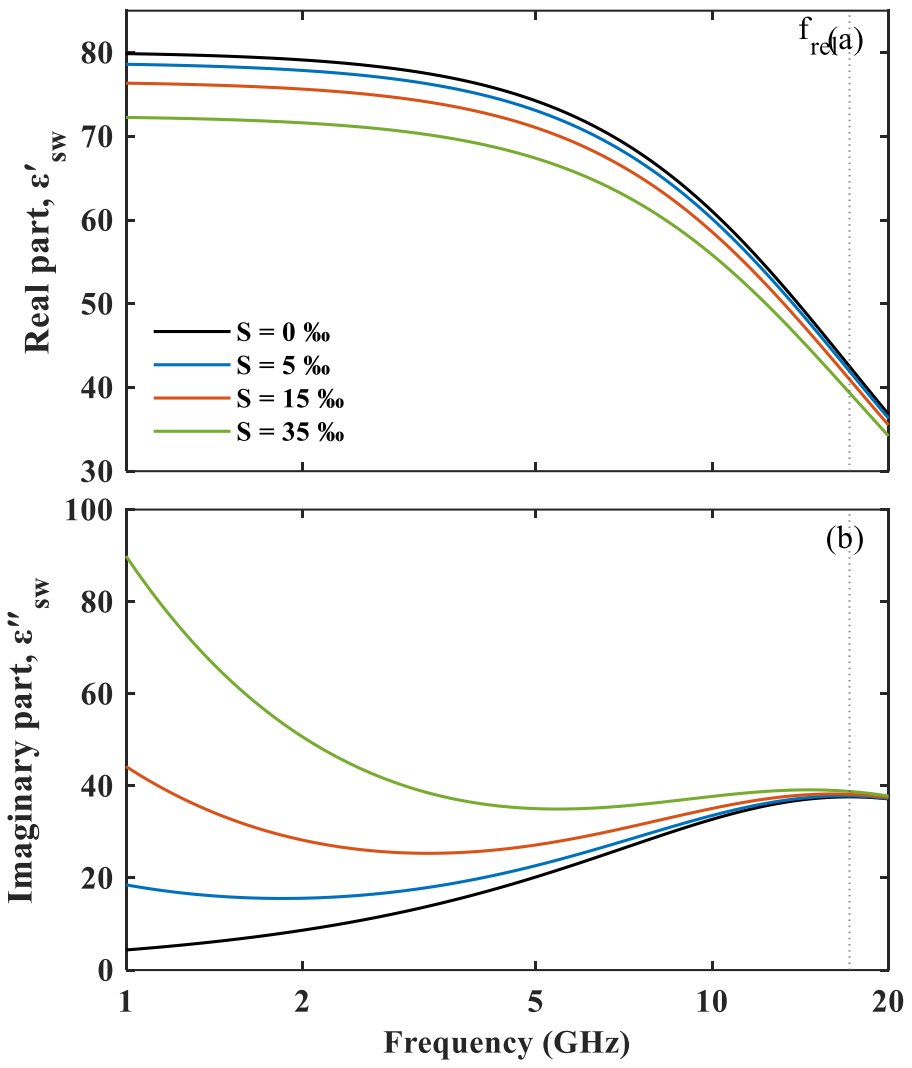

Fig. 7. Complex permittivity of saline water at 20 °C versus frequency for salinities of 0, 5, 15 and 35‰: (a) real part $\varepsilon'_{sw}$ and (b) imaginary part $\varepsilon''_{sw}$, computed with (7) and (8) using the Klein–Swift parameters [73]. The dotted line marks the relaxation frequency of pure water (about 17 GHz). Salinity slightly lowers $\varepsilon'_{sw}$ but strongly raises $\varepsilon''_{sw}$ at the lower frequencies through the ionic conduction term in (8).

## *A. Dielectric Permittivity Spectroscopy of Soil*

As a heterogeneous porous medium comprising mineral solids, organic matter, bound water, free water, and air, soil exhibits a complex dielectric response that varies across the electromagnetic spectrum. This behaviour results from the coexistence of multiple polarisation and conduction mechanisms, each dominating specific frequency ranges. Consequently, dielectric spectroscopy, which characterises the complex permittivity $\varepsilon^*(f)$ continuously over frequency rather than at isolated points, provides a powerful framework for interpreting soil–electromagnetic interactions. By simultaneously resolving the real ($\varepsilon'$) and imaginary ($\varepsilon''$) components of $\varepsilon^*(f)$, broadband dielectric measurements, typically spanning from kilohertz to gigahertz, enable discrimination among regimes governed by ionic conduction, interfacial polarisation, and dipolar water relaxation [70] [74] [75] [76] .

At low frequencies, generally within the kilohertz-to-megahertz range, dielectric behaviour is strongly influenced by ionic conduction in the pore solution and electrode polarisation phenomena. In this region, $\varepsilon''$ dominates and the response is highly sensitive to salinity, ion concentration, and temperature. Although valuable for probing electrolytic processes, this band provides limited selectivity for accurate VWC estimation. As frequency increases into the radio-frequency and microwave bands (from several megahertz to a few gigahertz), interfacial polarisation (Maxwell–Wagner effects) and dipolar relaxation of water molecules progressively prevail. The strong dielectric contrast between liquid water and soil minerals in this region renders $\varepsilon'$ highly sensitive to VWC, explaining the widespread use of this band in conventional TDR and FDR soil-moisture sensing techniques. At still higher frequencies, particularly in the tens of gigahertz and beyond, additional dispersion processes emerge, enabling partial differentiation between bound and free water fractions. Although this regime offers substantial diagnostic capability, its practical implementation is constrained by stronger attenuation, reduced penetration depth, and increased instrumentation complexity [77].

Driven by these considerations, recent studies have increasingly adopted broadband dielectric spectroscopy to achieve high-resolution, multiparameter soil characterisation. Experimental approaches employing vector network analyzers, resonant cavities, open-ended coaxial probes, waveguide cells, and in-situ sensing structures have been used to reconstruct dielectric spectra across several decades of frequency, thereby quantifying the combined influence of moisture, salinity, bulk density, and temperature on both $\varepsilon'$ and $\varepsilon''$. This growing body of work underpins the development of empirical and semi-physical dielectric mixing models, including classical formulations such as Topp’s relationship and more advanced models such as those of Dobson and Mironov [78].

Significant variation in effective soil permittivity also occurs in the intermediate radio-frequency range, particularly between approximately 10 and 300 MHz, where multiple polarisation mechanisms coexist. In this band, the transition from conduction-dominated to displacement-current–dominated behaviour becomes evident, while the combined influence of interfacial polarisation, bound-water relaxation, and ionic losses is maximised. Consequently, $\varepsilon'$ exhibits enhanced sensitivity to VWC, whereas $\varepsilon''$ strongly reflects salinity and surface-conduction effects. These coupled mechanisms generate pronounced dispersion that is far less apparent at very low frequencies dominated by ionic drift or at gigahertz frequencies dominated by free-water relaxation. As a result, the 10–300 MHz band represents a uniquely informative spectral window for joint characterisation of soil moisture and salinity. Fig. 8(a) presents the fabricated soil samples, where Fig. 8 (b) shows the measurement of the real part of permittivity and Fig. 8(c) shows the measurement of the imaginary part of permittivity. The dielectric measurements were performed using a dielectric assessment kit (DAK) connected to a vector network analyser (VNA), enabling accurate extraction of the complex permittivity over the investigated frequency range. [71].

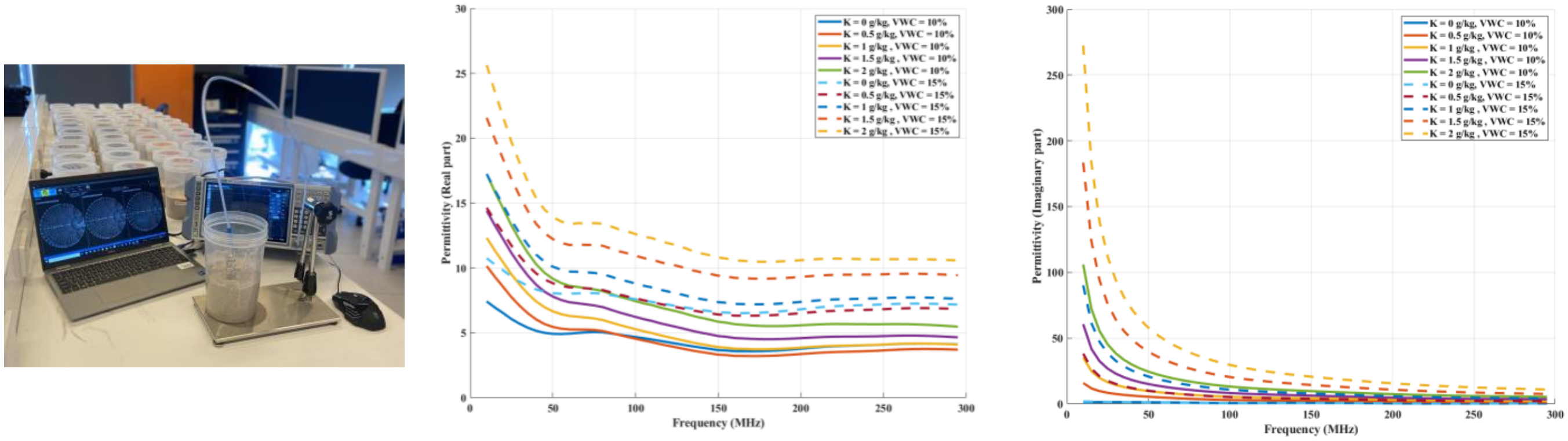

(a) (b) (c)

Fig. 8. (a) Soil samples for permittivity measurement, and the DAK and VNA system. Measurement results of DAK and VNA system (b) real part of permittivity and (c) imaginary part of permittivity as a function of frequency (10-295 MHz) for VWC levels of 10% and 15% across 5 potassium levels (0, 0.5, 1, 1.5, 2 g/kg), [71].

## *B. Electrical Conductivity Spectroscopy of Soil*

Electrical conductivity spectroscopy provides a frequency-domain framework for characterising charge-transport processes in soil, extending beyond conventional single-frequency or quasi-DC measurements. Although soil conductivity is fundamentally governed by ionic transport in the pore water, its frequency-dependent response reflects a combination of physical and electrochemical processes associated with soil composition, pore geometry, and interfacial phenomena. As such, conductivity spectroscopy has emerged as a powerful diagnostic tool, particularly for salinity assessment and broader physicochemical soil characterisation [79].

At very low frequencies, typically below a few kilohertz, the measured conductivity is dominated by bulk ionic conduction within the pore water, as dissolved ions can fully follow the applied electric field and macroscopic conduction pathways remain active. However, measurements in this range are significantly influenced by electrode polarisation and charge accumulation at the soil–electrode interface, which may lead to overestimation of true bulk conductivity. As frequency increases into the kilohertz-to-megahertz range, limitations in ionic mobility become increasingly pronounced. Ions are no longer able to respond instantaneously to the oscillating field, resulting in interfacial charge accumulation at solid–liquid boundaries. This Maxwell–Wagner polarisation introduces frequency-dependent dispersion in the apparent conductivity and enhances dielectric losses. This intermediate-frequency regime is particularly important because it enables partial separation of bulk pore-water conduction from surface conduction pathways associated with clay minerals and the electrical double layer. At higher frequencies, generally in the hundreds of megahertz to gigahertz, the dominant transport mechanism transitions from ionic conduction to displacement currents. In this region, the electrical response of soil becomes increasingly governed by dipolar polarisation of free and bound water molecules, the real part of conductivity decreases, and relaxation features associated with Debye-type dielectric processes become prominent. This gradual transition from conduction-dominated to polarisation-dominated behaviour forms the physical basis of combined conductivity–permittivity spectroscopy [28] [80] [41] [72].

By exploiting this frequency dependence, conductivity spectroscopy enables separation of contributions from pore-water salinity, bound-water effects, and interfacial charges associated with clay minerals. Unlike conventional EC measurements that provide a single bulk value, spectral analysis yields richer information regarding soil structure and electrochemical state, supporting applications such as salinity estimation and soil textural classification. Recent experimental research has applied broadband conductivity measurements to investigate these mechanisms [81].

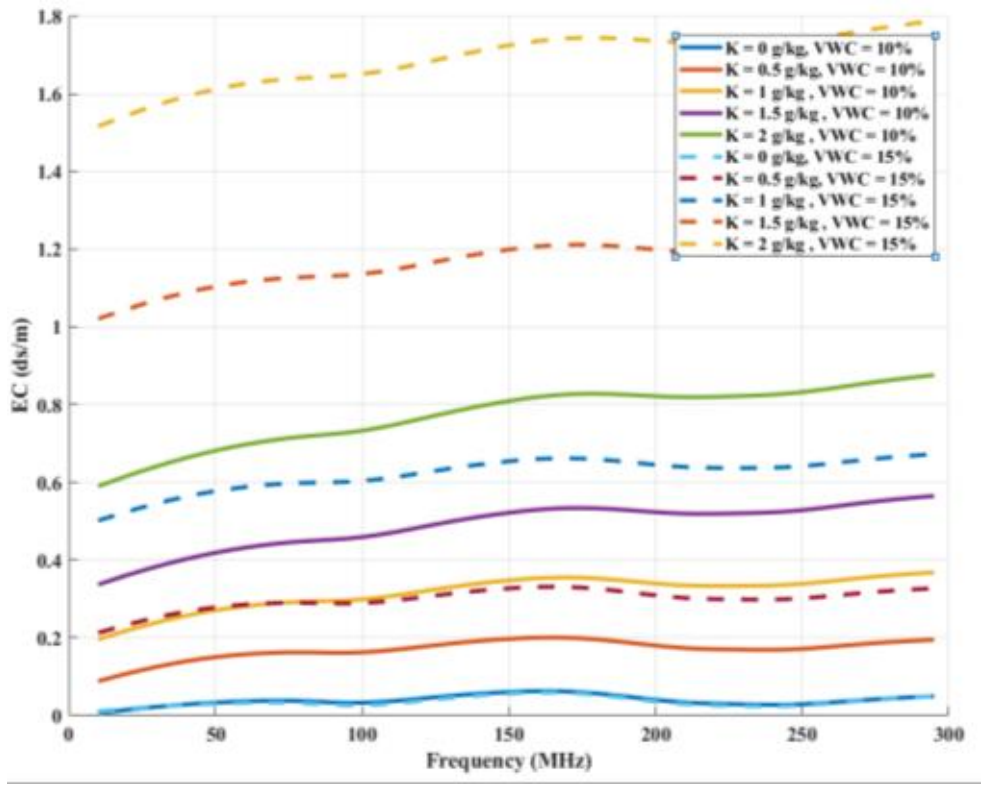

Fig. 9 .Measurement of DAK and VNA system, EC as a function of frequency (10-295 MHz) for VWC levels of 10% and 15% across 5 potassium levels (0, 0.5, 1, 1.5, 2 g/kg) [81].

Early work predominantly employed low-frequency four-electrode configurations and Wenner arrays for field-scale salinity mapping, forming the foundation of geoelectrical monitoring. Subsequent laboratory studies extended measurements into higher frequency ranges using LCR (Inductance, Capacitance, Resistance) meters, impedance analyzers, and stepped-frequency excitation systems, where electrode polarisation effects are reduced and intrinsic soil properties become more evident. These investigations consistently demonstrate weak frequency dispersion in sandy soils and pronounced dispersion in clay-rich soils due to higher cation-exchange capacity and enhanced surface conduction pathways, establishing conductivity spectroscopy as an effective diagnostic indicator of soil type and physicochemical behaviour [78].

Recent advances in broadband characterisation have further enabled simultaneous retrieval of conductive and dielectric responses over wide frequency ranges, typically from several kilohertz to tens of megahertz. By separating conduction losses from dielectric relaxation effects, these approaches significantly improve the reliability of salinity estimation. Multi-frequency conductivity analysis has increasingly been combined with inversion frameworks and machine-learning techniques to estimate pore-water conductivity independently of VWC, supporting precision agriculture and hydrological modelling [44]. In frequency domain, particularly within the 10–300 MHz band, soil EC exhibits a clear salinity dependence because ionic charge transport and interfacial charge accumulation contribute directly to the loss term extracted from complex permittivity. In this study, broadband characterisation was performed across 10–300 MHz for five potassium concentration levels (0, 0.5, 1, 1.5, and 2 g/kg) to quantify how increasing ionic content modifies the conductivity-related response with frequency. Frequency-dependent EC measurements under different salinity and moisture conditions are shown in Fig. 9 [81].

## IV. Moisture and Salinity Models Based on Permittivity and Electrical Conductivity

Models for estimating soil moisture and salinity from dielectric permittivity and EC constitute the essential analytical bridge between electromagnetic measurements and the underlying hydrological and physicochemical state of soil. Since both VWC and salt concentration strongly influence the soil’s complex electrical response, these models are designed to convert frequency-dependent permittivity and conductivity observables into reliable estimates of moisture and salinity [82] [83]. In this section, the key soil moisture and salinity models that are derived from dielectric permittivity and EC are reviewed. The discussion focuses on how permittivity and conductivity responses are translated into quantitative estimates of VWC and salinity, highlighting the underlying assumptions, applicability ranges, and limitations of these models.

### *A. Dielectric Permittivity–Based Models for Soil Water Content Estimation*

As soil moisture increases, air in the pores is replaced by water, and the bulk permittivity rises substantially. This contrast has motivated empirical, semi-empirical and physically based models that relate the apparent permittivity $K_a$ to $\theta$. $K_a$ approximately equals the relative permittivity $\varepsilon'$ at high frequencies and under low-loss conditions. It deviates from $\varepsilon'$ at low frequencies and in saline or clay-rich soils, where conduction losses, interfacial polarization and sensor geometry affect the measured response. The most influential empirical formulation is the Topp model. It was derived from TDR measurements on four mineral soils and relates $K_a$ to VWC through a cubic polynomial [30, 49, 50]:

$$\begin{aligned} \theta = {} & -5.3 \times 10^{-2} + 2.92 \times 10^{-2} K_a \\ & - 5.5 \times 10^{-4} K_a^2 \\ & + 4.3 \times 10^{-6} K_a^3. \end{aligned} \tag{16}$$

The same calibration is often written in forward form [84]:

$$K_a = 3.03 + 9.3\,\theta + 146.0\theta^2 - 76.7\,\theta^3. \tag{17}$$

The Topp model has become a reference calibration because it is simple and robust for many mineral soils. It assumes, however, low salinity and low clay content. In clay-rich and organic soils, bound water lowers the permittivity at a given $\theta$, so Topp underestimates $\theta$. In saline soils, by contrast, conduction losses raise the apparent permittivity and can cause overestimation, particularly for lower-frequency sensors. Separate calibrations have therefore been proposed, such as Eq. (18) for organic soils [84]:

$$K_a = 1.74 - 0.34\,\theta + 135\,\theta^2 - 55.3\,\theta^3 \tag{18}$$

Although water content is a major contributor to the bulk dielectric response of soil, it is not the only controlling factor. Predicting VWC based solely on permittivity can therefore be unreliable in soils with varying texture, clay or organic content, density, or salinity. While the Topp equation performs well for sandy and loamy soils, it often produces errors in clayey or organic soils because additional mechanisms influence the dielectric response. To better capture these effects, multiparameter dielectric mixing models have been developed that incorporate factors such as porosity and bulk density. For instance, Wang et al. [85] proposed the model in Equation (19), where parameters such as transition moisture $(\theta_t)$, porosity $(\eta)$, and a fitting coefficient $(\gamma)$ are included to more accurately describe permittivity across different soil conditions.

$$\varepsilon = \theta \left( \varepsilon_i + (\varepsilon_\omega - \varepsilon_i) \times \frac{\theta}{\theta_t} \gamma \right) + (\eta - \theta)\varepsilon_a + (1 - \eta)\varepsilon_r \tag{19}$$

Equation (19) is applied for $\theta \leq \theta_t$, where $\varepsilon_\omega, \varepsilon_i$, $\varepsilon_a$, and $\varepsilon_r$ represent the permittivity of water, ice, air, and rock, respectively Here, $\theta_t$ is the transition moisture, $\gamma$ is a fitting parameter, and $\eta$ represents soil porosity.

Beyond purely empirical approaches, semi-empirical dielectric mixing models aim to incorporate physical descriptors of the soil matrix. A widely used formulation in this category is the Dobson-type model, which represents soil as a composite medium whose effective dielectric response depends on bulk density, particle density, water content, and the dielectric properties of individual phases, as given in Equation (20) [86]:

$$\varepsilon_{\text{soil}}^{\alpha} = 1 + \frac{\rho_b}{\rho_s} (\varepsilon_s^{\alpha} - 1) + m_v^{\beta} \varepsilon_{sw}^{\alpha} - m_v, \tag{20}$$

where $\rho_b$ and $\rho_s$ denote bulk and particle densities, $\varepsilon_s$ is the permittivity of dry soil solids, $m_v$ is VWC, and $\varepsilon_{sw}$ represents the (generally complex) permittivity of soil water. The exponent $\alpha$ (typically near 0.65) and the texture-dependent parameter $\beta$ are empirically determined. Compared with single-polynomial models, this framework allows partial compensation for variations in soil texture and density, although it still assumes a quasi-homogeneous pore structure.

In an extended formulation, the Dobson-type model explicitly accounts for both the real and imaginary components of soil permittivity. The real permittivity $\varepsilon'$ is predominantly governed by VWC due to the high intrinsic permittivity of liquid water relative to soil minerals, whereas the imaginary component $\varepsilon''$ is strongly linked to soil salinity through conduction losses and dielectric absorption. In this framework, the components are expressed as Equations (21) and (22) [18] [60]:

$$\varepsilon'_{\text{soil}} = [1 + \frac{\rho_b}{\rho_s}(\varepsilon_s^{\alpha} - 1) + m_v^{\beta'} \varepsilon_{sw}^{\alpha} - m_v]^{1/\alpha} \tag{21}$$

$$\varepsilon''_{\text{soil}} = [m_v^{\beta''} {\varepsilon''}_{sw}^{\alpha}]^{1/\alpha} \tag{22}$$

where the texture-dependent exponents $\beta'$ and $\beta''$ (with $\alpha = 0.65$) are given by Equations (23) and (24) [60]:

$$\beta' = \frac{127.48 - 0.519S - 0.152C}{100}, \tag{23}$$

$$\beta'' = \frac{133.797 - 0.603S - 0.166C}{100}, \tag{24}$$

and S and C denote the volumetric fractions of sand and clay, respectively. These correction terms explicitly incorporate soil texture, acknowledging that coarse-grained (sandy) and fine-grained (clay-rich) soils differ substantially in water-retention capacity and ionic mobility. As clay content increases, the bound-water fraction and surface-conduction effects also increase, thereby amplifying $\varepsilon''$ and modifying the frequency-dependent loss profile.

An alternative physically motivated approach is the geometric mean theory (GMT), in which the effective permittivity is represented as a multiplicative combination of the air, water, and solid phases, as given in Equation (25)[87] :

$$\varepsilon_{\text{eff}} = \varepsilon_s^{(1-\phi)} \, \varepsilon_w^{\theta} \, \varepsilon_a^{(\phi-\theta)} \tag{25}$$

where $\phi$ denotes porosity and $\varepsilon_a$, $\varepsilon_w$, and $\varepsilon_s$ are the dielectric permittivities of air, water, and solid minerals, respectively. Unlike linear or arithmetic mixing formulations, the geometric mean model constrains $\varepsilon_{\text{eff}}$ within physically realistic bounds and more accurately captures the nonlinear evolution of phase connectivity as soil transitions from dry to partially saturated states.

A major refinement in dielectric-based soil characterisation involves distinguishing between bound-water and free-water fractions. Water molecules residing near mineral surfaces are tightly bound within hydration shells and display reduced permittivity (≈ 3–20) and slower relaxation dynamics compared with bulk free water (≈ 80). Thus, the effective permittivity can be represented as given in Equation (26) [85]:

$$\varepsilon_{eff} = \alpha\varepsilon_{bw} + (1 - \alpha)\varepsilon_{fw}, \tag{26}$$

where $\alpha$ denotes the volumetric fraction of bound water, which increases with clay mineralogy, specific surface area, and cation exchange capacity. This framework explains why Topp’s cubic model systematically underestimates VWC in clay-rich soils: a significant portion of pore water contributes only weakly to the dielectric response due to restricted relaxation.

From a complementary perspective, several models have been proposed to describe explicitly the dependence of the dielectric constant of water on temperature and salinity. In one formulation, the real and imaginary components of water permittivity are expressed as functions of temperature T (in °F) and salinity S (in thousands of parts per million, kppm). As temperature increases, the real part decreases, as shown in Equation (27), whereas the imaginary part, given in Equation (28), remains unaffected by temperature changes [73]:

$$\begin{aligned} \varepsilon'_w = 94.88 &- 0.2317\mathrm{T} + 0.000217T^2 - 0.1556 \\ &- 0.413S + 0.00158S^2 \end{aligned} \tag{27}$$

$$\varepsilon''_w = \varepsilon'_w tan\delta_w = 5.66 + 2.65S - 0.0045S^2 \tag{28}$$

This formulation allows separate examination of how temperature and salinity influence the dielectric properties of water. Following this approach, the Klein model expresses the static dielectric constant of saline water as given in Equation (29), where the dielectric constant of pure water is defined in Equation (30) and the salinity-dependent factor is specified in Equation (31) [88] [73]:

$$\varepsilon_{sw0}(T, S) = \varepsilon_{sw0}(T, 0) \times a(T, S) \tag{29}$$

$$\begin{aligned} \varepsilon_{sw0}(T, 0) = 87.134 &- 0.1949T - 0.01276T^2 \\ &+ 0.0002491T^3 \end{aligned} \tag{30}$$

$$\begin{aligned} a(T, S) = 1 &+ 1.613 \times 10^{-5}TS - 3.656 \times 10^{-3}S \\ &+ 3.21 \times 10^{-5}S^2 \\ &- 4.232 \times 10^{-7}S^3 \end{aligned} \tag{31}$$

This model provides an efficient way to incorporate salinity effects into dielectric constant calculations and thereby improves the accuracy of dielectric behavior predictions for saline water, which in turn feeds into soil-mixing models. In addition to empirical and semi-empirical approaches, several studies have investigated dielectric mixture models for estimating the effective permittivity of soil as a heterogeneous medium. These works compare and evaluate multiple mixture formulations to identify suitable models for describing the dielectric behaviour of moist soils, particularly at microwave frequencies [89] [30].

By jointly analyzing $\varepsilon'$ and $\varepsilon''$, researchers have demonstrated the feasibility of estimating moisture and salinity simultaneously, thereby resolving the long-standing ambiguity between ionic losses and volumetric water effects. Because $\varepsilon''$ is strongly correlated with bulk EC, it provides a salinity-sensitive observable in hybrid sensing systems that combine TDR signatures with impedance or dielectric spectroscopy. This integrated approach marks a transition from purely empirical calibration curves toward physically informed, dual-parameter sensing platforms [71]. To capture more complex interactions among salinity, VWC, porosity, and frequency, more advanced permittivity models have introduced polynomial sub-functions rather than fixed coefficients. In one such formulation, the real part of soil permittivity is expressed as shown in Equation (32) [71] [90]:

$$\varepsilon'(\theta_w, S, n_e, f) = \left[\frac{A'(\theta_w, S)}{1 + B'(\theta_w, S) \times f} + C'(\theta_w, S)\right] \times F'(\theta_w, S, n_e) \tag{32}$$

where $\theta_w$ denotes VWC, $S$represents salinity, $n_e$ is a normalized porosity-related (electron) parameter, and $f$ is frequency. The model incorporates multiple polynomial sub-functions with distinct coefficients, whose characteristics are summarized in TABLE I. According to [79], clay-rich or altered tuff soils generally exhibit higher overall porosity compared to sandy soils. Further theoretical and implementation details can be found in [71].

TABLE I
TYPES OF THE SUB-FUNCTIONS USED IN EQUATION (32).

| Num | Function | Type |
| --- | --- | --- |
| 1 | $A'(\theta_w, S)$ | Third-order multivariate polynomial in $\theta_w$ and $S$ |
| 2 | $B'(\theta_w, S)$ | Second-order polynomial in $\theta_w$and $S$ |
| 3 | $C'(\theta_w, S)$ | Second-order polynomial in $\theta_w$and $S$ |
| 4 | $F'(\theta_w, S, n_e)$ | Linear combination in $\theta_w$and $S$ multiplied by normalized $n_e$ |

The applicable ranges for the model inputs are as follows:

$$S \sim [0, 2] \frac{g}{kg}, \; f \sim [10,295] \; MHz, \; \theta_w \sim [1,15]\%$$

A summary of the models introduced in this section is provided in TABLE II.

## *B. Electrical Conductivity Models for Soil Salinity and Moisture Characterisation*

EC models provide a complementary pathway to permittivity-based formulations by directly linking the bulk electrical response of soil to its salinity and moisture conditions. Electrical conduction in soil arises primarily from ionic transport within the pore water and charge migration along particle surfaces, making EC highly sensitive to both dissolved salt concentration and degree of saturation. As such, conductivity-based models form a quantitative basis for estimating soil salinity and, indirectly, VWC using in-situ probes or laboratory measurements [91] [92] [93] [94] [95]. At the macroscopic scale, the apparent EC of soil, $EC_a$, is commonly represented as the superposition of bulk (liquid-phase) conduction and surface-conduction mechanisms, as given in Equation (33) [79] [96]:

$$EC_a = EC_b + EC_s, \tag{33}$$

where $EC_b$ denotes conduction through the pore water (controlled by ionic concentration and mobility), and $EC_s$represents surface conduction associated with charge transport within the electrical double layer at the solid–liquid interface. The surface term becomes increasingly significant in clay-rich or organic soils due to their higher specific surface area and cation exchange capacity [97] [98] [99].

A foundational relationship describing soil EC is Archie’s law [100], originally formulated for saturated sedimentary formations. Assuming a non-conductive solid matrix and conduction occurring solely through the electrolyte phase in interconnected pores, the apparent conductivity is expressed as in Equation (34):

$$EC_a = a \, \sigma_w \, \phi^m, \tag{34}$$

where $\sigma_w$ is the pore-water conductivity, $\phi$ is porosity, $a$ is an empirical constant, and $m$is the cementation exponent characterising pore connectivity and tortuosity (typically $m \approx 1.3$–2.0 for natural soils, depending on texture and structure). While Archie’s law captures the essential physics of ionic conduction in well-connected pore networks, it neglects surface conduction and therefore tends to underestimate EC in fine-textured, saline, or chemically reactive soils. To extend Archie’s formulation to unsaturated conditions, a saturation-dependent term is introduced to account for the progressive activation of conductive pathways with increasing water content, as shown in Equation (35) [101]:

TABLE II
SUMMARY OF PERMITTIVITY -BASED EQUATIONS AND VARIABLES USED IN SOIL MOISTURE AND SALINITY ESTIMATION MODELS

| Model | Equation | Variable and Description |
| --- | --- | --- |
| Topp [49, 50] | $\theta = -5.3 \times 10^{-2} + 2.92 \times 10^{-2} K_a - 5.5 \times 10^{-4} K_a^2 + 4.3 \times 10^{-6} K_a^3$ | Apparent permittivity $K_a$ to VWC ($\theta$) |
| Polynomial model[84] | $K_a = 3.03 + 9.3\,\theta + 146.0\theta^2 - 76.7\,\theta^3.$ | Aapparent relative permittivity ($\varepsilon_r$) |
| Polynomial model [84] | $K_a = 1.74 - 0.34\,\theta + 135\,\theta^2 - 55.3\,\theta^3$ | Aapparent relative permittivity ($\varepsilon_r$) |
| Wang et al. [85] | $\varepsilon = \theta \left(\varepsilon_i + (\varepsilon_\omega - \varepsilon_i) \times \frac{\theta}{\theta_t} \gamma\right) + (\eta - \theta)\varepsilon_a + (1 - \eta)\varepsilon_r$ | Transition moisture ($\theta_t$), porosity ($\eta$), and a fitting coefficient ($\gamma$) |
| Dobson-type model [86] | $\varepsilon_{\text{soil}}^{\alpha} = 1 + \frac{\rho_b}{\rho_s}(\varepsilon_s^{\alpha} - 1) + m_v^{\beta} \varepsilon_{sw}^{\alpha} - m_v$ | $\rho_b$ and $\rho_s$ denote bulk and particle densities, $\varepsilon_s$ is the permittivity of dry soil solids, $m_v$ is VWC, and $\varepsilon_{sw}$ represents the (generally complex) permittivity of soil water. |
| GMT Model [87] | $\varepsilon_{\text{eff}} = \varepsilon_s^{(1-\phi)} \, \varepsilon_w^{\theta} \, \varepsilon_a^{(\phi-\theta)}$ | $\phi$ denotes porosity and $\varepsilon_a$, $\varepsilon_w$, and $\varepsilon_s$ are the dielectric permittivities of air, water, and solid minerals, respectively |
| Distinguishing between bound-water and free-water model [85] | $\varepsilon_{eff} = \alpha\varepsilon_{bw} + (1 - \alpha)\varepsilon_{fw}$ | α denotes the volumetric fraction of bound water ($\varepsilon_{bw}$) *and* $\varepsilon_{fw}$ *denotes* permittivity of free water |
| Temperature and salinity dependent model [73] | $\varepsilon_w' = 94.88 - 0.2317\text{T} + 0.000217T^2 - 0.1556 - 0.413S + 0.00158S^2$ | Temperature T (in °F) and salinity S (in thousands of parts per million, kppm) |
| Klein model [88] [73] | $\varepsilon_{sw0}(T, S) = \varepsilon_{sw0}(T, 0) \times a(T, S)$ | T (Temperature), and S (salinity) |
| Frequency -based model [71] [90] | $\varepsilon'(\theta_w, S, n_e, f) = \left[\frac{A'(\theta_w, S)}{1 + B'(\theta_w, S) \times f} + C'(\theta_w, S)\right] \times F'(\theta_w, S, n_e)$ | $S \sim [0, 2] \frac{g}{kg}, \; f \sim [10,295] \; MHz, \; \theta_w \sim [1,15]\%$ |

$$EC_a = a \, \sigma_w \, \phi^m \, S_w^n, \tag{35}$$

where $S_w$ is the degree of saturation and $n$ is the saturation exponent. This modification captures the nonlinear increase in EC as soil transitions from thin-film conduction at low water contents to bulk pore-water conduction near saturation. In the limit $S_w \rightarrow 1$, the expression reduces to the original saturated Archie’s law. For soils in which surface conduction cannot be neglected, dual-conduction models explicitly separate liquid-phase and surface contributions, as shown in Equation (36) [96] [63]:

$$EC_a = EC_w \, \theta T + EC_s, \tag{36}$$

where $EC_w$ is the pore-water conductivity, $\theta$ is VWC, and $T$ is a geometric factor related to pore connectivity and tortuosity. This formulation provides a physically meaningful description of electrical transport by accounting for both electrolyte conduction and surface charge migration, and it is widely employed in laboratory calibrations and field-scale EC sensing.

Rhoades et al. introduced [96] the concept of saturated paste extract conductivity, $EC_e$, as a practical index for agronomic salinity assessment. Here, $EC_e$ denotes the conductivity of the soil solution extracted from a saturated paste and reflects the concentration of soluble salts available to plant roots. It remains the standard reference metric for evaluating soil salinity in agricultural practice. An empirical relationship linking bulk EC, saturated paste conductivity, and soil water content is commonly written as in Equation (37):

$$EC_a = b_1 EC_e + b_2 \theta + b_3, \tag{37}$$

where $b_1$, $b_2$, and $b_3$ are experimentally determined regression coefficients. This linearised formulation is widely used to translate field EC measurements into salinity estimates under variable moisture conditions, particularly in irrigated systems. A physically based relationship was introduced to transform pore-water conductivity into saturated paste extract conductivity, as expressed in Equation (38) [102] [103] [104] [105]:

$$EC_w = \frac{EC_e \, \rho_b \, S_p}{100 \, \theta_w}, \tag{38}$$

where $\rho_b$ is soil bulk density, $S_p$ is the saturation percentage, and $\theta_w$ is VWC. This relationship highlights the coupled dependence of soil conductivity on salinity, density, and moisture, demonstrating that changes in either ionic strength or water content directly modify the effective conductive pathways within the soil matrix.

Because the effects of moisture and salinity on EC are strongly coupled and inherently nonlinear, numerous empirical and semi-empirical models have been proposed to jointly describe their contributions rather than treat them independently. Variations in VWC modify the continuity and geometry of conductive pathways, whereas salinity controls ionic strength and charge-carrier mobility within the pore fluid. A representative example is the EC–WS model proposed by Mu et al. [106], which integrates apparent EC and soil water saturation to estimate soil salt content (SSC), as expressed in Equation (39) [106]:

$$SSC = \rho_a EC_a + \rho_w \theta_c EC_w + b, \tag{39}$$

where $\rho_a$ and $\rho_w$ are empirical conversion coefficients, $\theta_c$ is the water saturation at the time of measurement, $EC_a$ is the apparent bulk conductivity, $EC_w$ is the pore-water conductivity, and $b$ represents residual salt content. The key strength of this formulation lies in its joint use of $EC_a$and $EC_w$, allowing it to implicitly account for soil texture, pore connectivity, and salinity gradients, rather than attributing conductivity variations solely to either moisture or salinity.

In [81], a unified dielectric–conductivity framework was introduced to improve the prediction accuracy of EC over a broad frequency range. The model accounts for the frequency-dependent behavior of both permittivity and salinity while explicitly incorporating soil porosity ($n_e$) as a key structural parameter governing charge transport and water retention. As shown in Equation (40), bulk soil water conductivity ($EC_w$) is estimated using four inputs: salinity $S$, VWC $\theta_w$, measurement frequency $f$, and porosity $n_e$.

$$EC_w(S, \theta_w, f, n_e) = \widehat{f_1}(S, \theta_w, f) f_2(n_e, S, \theta_w) \tag{40}$$

Here, a multi-segment parametric structure is adopted, in which the influence of each variable is treated separately. The first factor in (40) is expressed in more detail as Equation (41):

$$\widehat{f_1}(f, S, \theta_w) = f'_1(S, \theta_w) a(S, \theta_w) f^{b(S, \theta_w)} \tag{41}$$

where $f_1'$, $a$, and $b$are sub-functions of salinity and water content. The types of sub-functions used in Equation (40) and (41) are summarised in TABLE III, which defines their mathematical form: the applicable parameter ranges for this model are$S \in [0,2]$ g/kg, $f \in [10,295]$ MHz, $\theta_w \in [1,15]\%$.

A summary of the models introduced in this section is provided in TABLE IV.

TABLE III
TYPES OF THE SUB-FUNCTIONS USED IN EQUATIONS (40) AND (41).

| Num | Function | Type |
| --- | --- | --- |
| 1 | $f'_1(S, \theta_w)$ | Power function with exponent as mixed polynomial of $S$ and $\theta_w$ |
| 2 | $a(EC_e, \theta_w)$ | Multiplicative quadratic polynomial in $S$ and $\theta_w$. |
| 3 | $b(EC_e, \theta_w)$ | General second-order polynomial in $S$ and $\theta_w$ with cross-term |
| 4 | $f_2(n_e, S, \theta_w)$ | Normalised power-law function in $n_e$ with polynomial exponent in $\theta_w$ and $S$ |

## V. TEMPERATURE MODELS BASED ON PERMITTIVITY AND ELECTRICAL CONDUCTIVITY

Temperature is one of the most influential environmental factors governing the electrical response of soils. Variations in temperature directly affect the molecular dynamics of water, viscosity, ionic mobility, and dipole relaxation behaviour, leading to measurable changes in both dielectric permittivity ($\varepsilon$) and EC. As temperature increases, the dielectric constant of free water systematically decreases, while the behaviour of bound water in clay-rich soils can further modify the effective permittivity, particularly under different saturation states. At the same time, rising temperature enhances ionic mobility, resulting in increased EC for a given salinity level.

TABLE IV
SUMMARY OF ELECTRICAL CONDUCTIVITY -BASED EQUATIONS AND VARIABLES USED IN SOIL MOISTURE AND SALINITY ESTIMATION MODELS

| Model | Equation | Variable and Description |
| --- | --- | --- |
| Archie Model [100] | $EC_a = a\,\sigma_w\,\phi^m,$ | $\sigma_w$ is the pore-water conductivity, $\phi$ is porosity, $a$ is an empirical constant |
| Modified Archie Model [101] | $EC_a = a\,\sigma_w\,\phi^m\,S_w^n$ | $S_w$ is the degree of saturation and $n$ is the saturation exponent |
| Rhoades et al. [96] | $EC_a = b_1 EC_e + b_2\theta + b_3$ | $EC_e$ denotes the conductivity of the soil solution, $b_1$, $b_2$, and $b_3$ are experimentally determined regression coefficients. |
| physically based relationship [102] [103] [104] [105] | $EC_w = \dfrac{EC_e\,\rho_b\,S_p}{100\,\theta_w}$ | $\rho_b$ is soil bulk density, $S_p$ is the saturation percentage, and $\theta_w$ is VWC. |
| Mu et al. [106] | $SSC = \rho_a EC_a + \rho_w\theta_c EC_w + b,$ | Soil salt content (SSC), $\rho_a$ and $\rho_w$ are coefficients, $\theta_c$ is the water saturation, $EC_a$ is the apparent bulk conductivity, $EC_w$ is the pore-water conductivity, and $b$ represents residual salt content. |
| Frequency -based model [71] | $EC_w(S,\theta_w,f,n_e) = \hat{f}_1(S,\theta_w,f)f_2(n_e,S,\theta_w)$ | $S \sim [0,2]\dfrac{g}{kg},\; f\sim[10,295]\,MHz,\; \theta_w \sim[1,15]\%$ |

Consequently, neglecting temperature effects can introduce significant errors in the simultaneous estimation of soil moisture and salinity. This section therefore reviews the underlying physical mechanisms and empirical formulations describing ε(T) and EC(T), highlights their frequency dependence, and underscores the necessity of temperature compensation in soil sensing systems for agricultural, hydrological, and environmental monitoring applications [107] [108] [109].

## *A. Temperature Dependence of Soil Dielectric Permittivity*

Temperature exerts a direct and quantifiable influence on both the dielectric permittivity and EC of soil, primarily through its impact on water molecular dynamics, viscosity, dipole relaxation behaviour, and ionic mobility. Since the dielectric response of soil is dominated by its water phase, temperature-induced changes in water permittivity are directly reflected in the bulk dielectric properties measured by electromagnetic sensing techniques [110] [111]. As the temperature increases, enhanced molecular agitation reduces dipole alignment in liquid water, leading to a systematic decrease in its dielectric constant [112]. For pure water, the relative permittivity decreases from approximately $\varepsilon \approx 88$ at 0 °C to $\varepsilon \approx 73$ at 40 °C. Consequently, all dielectric-based soil sensing methods, including TDR, FDR, and impedance spectroscopy require explicit temperature compensation, particularly under outdoor agricultural conditions characterised by strong diurnal, seasonal, and spatial temperature gradients [113] [114] [115].

The temperature dependence of the liquid phase, particularly water, can be modelled empirically, as given in Equation (42) [87] [116].

$$\begin{aligned}\varepsilon_w(T) = 78.54[1 &- 4.579 \times 10^{-3}(T-25) \\ &+ 1.19 \times 10^{-5}(T-25)^2 \\ &- 2.8 \times 10^{-8}(T-25)^3]\end{aligned} \tag{42}$$

which captures the monotonic decrease in water permittivity with increasing temperature, with $T$ expressed in degrees Celsius. Around typical ambient conditions $T \approx 20\,C^0$ , the relative permittivity of liquid water is approximately 80, consistent with widely reported experimental observations. This behaviour is attributed to reduced hydrogen-bond stability, increased molecular activation energy, and weaker dipole coupling at elevated temperatures. Experimental studies further indicate that dielectric losses associated with the imaginary component of permittivity become more pronounced in saline soils and soils with high bound-water content, where temperature simultaneously affects ion mobility and interfacial polarisation [117].

Alternative empirical and semi-physical formulations have also been proposed to describe the temperature dependence of water permittivity. For example, the static relative dielectric permittivity can be expressed as a temperature-dependent cubic polynomial, as given in Equation (43) [118] [73] [107].

$$\begin{aligned}\varepsilon_w(T) = 87.74 &- 0.40008T + 9.398 \times 10^{-4}T^2 \\ &- 1.410 \times 10^{-6}T^3,\end{aligned} \tag{43}$$

where $T$ is given in degrees Celsius. Such models are commonly used within Debye-type and dispersive dielectric frameworks and provide comparable accuracy over environmentally relevant temperature ranges. Although differing in functional form and parameterisation, these models consistently predict a strong sensitivity of water permittivity to temperature, underscoring the importance of temperature compensation in dielectric-based soil moisture sensing. Fig. 10 compares two empirical models describing the temperature dependence of the relative permittivity of liquid water, as given by Equations (42) and (43).

Temperature variations also influence the relaxation frequency of water molecules, reflecting changes in dipolar reorientation dynamics. To account for this effect, a temperature-dependent empirical relationship for the relaxation frequency is proposed, as given in Equation (44) [107]:

$$\begin{aligned}f_{\text{rel}}(T) = (1.1109 \times 10^{-10} &- 3.824 \times 10^{-12}T \\ &+ 6.938 \times 10^{-14}T^2 \\ &- 5.096 \times 10^{-16}T^3)^{-1}\end{aligned} \tag{44}$$

where $T$ is the temperature in degrees Celsius and $f_{\text{rel}}$ is the relaxation frequency in hertz.

To minimise the influence of temperature on dielectric-based soil moisture estimation, Or and Wraith [107] proposed a physically consistent temperature–correction framework that operates directly on the measured bulk dielectric permittivity rather than on the retrieved VWC. Their results demonstrated that temperature effects on TDR measurements can be more robustly and unambiguously addressed by correcting the temperature-dependent bulk permittivity $\varepsilon_m$ using a first-order approximation, as given in Equation (45).

$$\varepsilon_m(T + \Delta T) \approx \varepsilon_m(T) + \frac{\partial \varepsilon_m}{\partial T}\Delta T \tag{45}$$

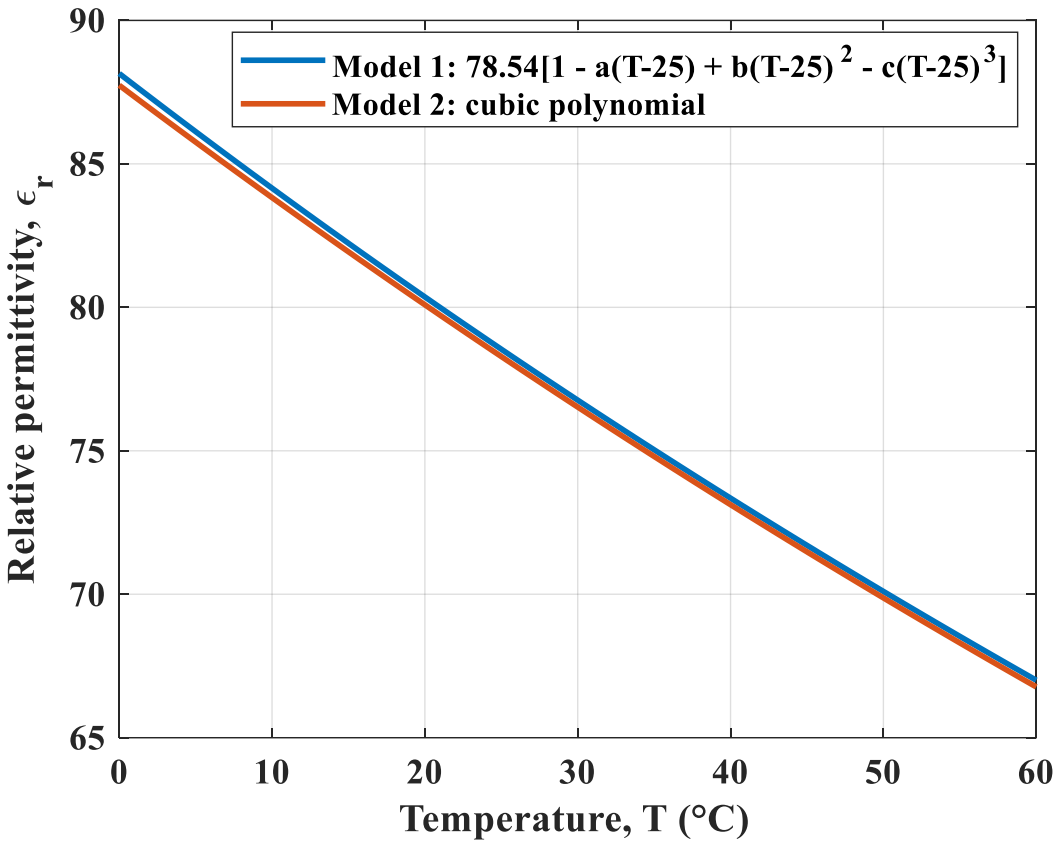

Fig. 10. Comparison of the temperature dependence of the relative dielectric permittivity of liquid water as predicted by Equations (42) and (43).

where the temperature derivative is obtained from a dielectric mixing model that explicitly incorporates the contributions of free water, rotationally hindered (bound) water, and soil mineral phases. In this formulation, $\varepsilon_m(T)$ is the measured bulk dielectric permittivity at temperature $T$, $\Delta T$ is the temperature change, and $\partial\varepsilon_m / \partial T$ denotes the temperature sensitivity of permittivity. The terms $\theta_{fw}$ and $\theta_{bw}$ represent the free-water and bound-water fractions, respectively, while $A_s$ and $\rho_b$ denote the soil specific surface area and bulk density.

In addition to its direct influence on the real part of permittivity, temperature significantly affects dielectric measurements through its impact on loss mechanisms represented by the imaginary component of the complex permittivity, $\varepsilon''$. Within the Debye framework, $\varepsilon''$ arises from both dipolar relaxation associated with the reorientation of water molecules and conductive losses related to ionic transport. Elevated temperatures enhance molecular and ionic mobility, increasing bulk EC and shifting the relaxation frequency toward higher values. At low frequencies, these effects result in increased dielectric losses and may lead to a slight elevation of the apparent real permittivity due to Maxwell–Wagner interfacial polarization, particularly in saline soils. At higher frequencies, however, ionic motion cannot follow the rapidly oscillating electric field, causing conductivity-related losses to diminish while relaxation losses dominate. This frequency-dependent interplay between temperature, salinity, and dielectric response directly influences signal attenuation and phase delay, complicating the extraction of moisture information and underscoring the necessity of joint temperature and salinity compensation in advanced dielectric-based soil sensing systems [116] [118].

## *B. Temperature dependence of soil EC*

Fundamentally, EC represents the ability of soil to conduct electric current and thus serves as a proxy for both ionic concentration and mobility within the pore fluid. In practice, EC is measured by applying an alternating current across a pair of electrodes and determining the resulting resistance. Bulk EC is obtained by multiplying the measured conductance (inverse resistance) by the cell constant, defined by the electrode geometry and spacing. Accurate interpretation of EC therefore requires careful control of temperature, frequency, and electrode configuration, particularly in heterogeneous or partially saturated soils [28].

Temperature strongly modulates soil EC through its effects on water viscosity and ionic mobility. As temperature increases, pore-water viscosity decreases and ionic diffusion coefficients increase, facilitating charge transport and resulting in higher measured EC. Consequently, EC measurements are inherently temperature-dependent and must be normalized to a reference temperature to enable meaningful comparison across diurnal and seasonal variations. In practical soil sensing, EC is commonly referenced to 25 °C [119]. A widely used empirical temperature correction is given by Equation (46) [120] [107].

$$EC_{25} = \frac{EC_T}{1 + \alpha(T - 25)}, \tag{46}$$

where $EC_T$ is the conductivity measured at temperature $T$(°C), and $\alpha$ is the temperature compensation coefficient, typically $\alpha \approx 0.019\ °C^{-1}$ for most agricultural soils. This linear correction is implemented in many commercial sensors (e.g., TEROS series) and ensures consistent salinity estimation under varying environmental conditions [120].

A more physically based temperature-dependent formulation relates electrical conductivity to ionic mobility, which is inversely proportional to water viscosity, as expressed in Equation (47):

$$EC(T) = EC(T_0)\, \frac{\mu(T)}{\mu(T_0)} \tag{47}$$

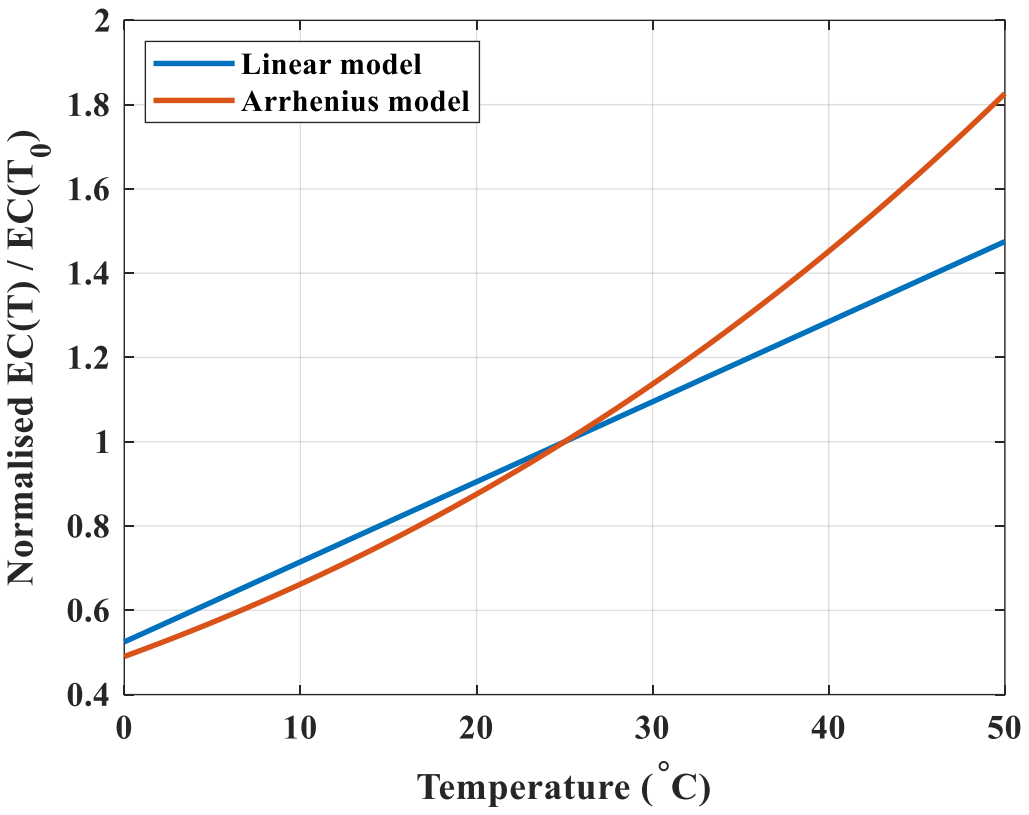

Fig. 11. Comparison of temperature-dependent behaviour predicted by the linear model and the Arrhenius-based model, illustrating their respective trends over the investigated temperature range.

where the ionic mobility $\mu(T)$ is inversely proportional to water viscosity. Using an Arrhenius-type approximation [63], this dependence may be written as in Equation (48):

$$EC(T) = EC(T_0)\exp[-\frac{E_a}{k}(\frac{1}{T + 273} - \frac{1}{T_0 + 273})] \tag{48}$$

with $E_a$ denoting the activation energy for ionic transport and $k$ the Boltzmann constant. This formulation better captures nonlinear temperature effects, particularly over wide temperature ranges or in saline soils where ion–water interactions are strong. Fig. 11 illustrates the variations predicted by the linear model given in Equation (46) and the Arrhenius-based model described in Equation (48).

## VI. SENSOR ARCHITECTURES FOR ELECTROMAGNETIC-BASED SOIL SENSING

A wide range of sensing technologies has been developed to translate the electrical properties of soil, most notably EC and dielectric permittivity, into measurable and physically meaningful signals [121]. These two properties form the backbone of most in-situ soil sensing systems, as they are directly linked to key soil state variables such as VWC, salinity, and pore structure. By applying controlled electrical or electromagnetic excitations and analysing the resulting response, these sensors enable indirect yet robust characterisation of soil conditions under both laboratory and field environments [25]. Fig. 12 presents a classification of soil sensors based on electromagnetic sensing principles. EC–based sensors exploit the ability of soil to conduct electric current through ionic motion in the pore water and along particle surfaces. By injecting an alternating current between electrodes and measuring the resulting voltage response, bulk soil conductivity can be inferred and related to salinity and moisture-dependent conductive pathways. In parallel, dielectric permittivity–based sensors rely on the interaction between electromagnetic fields and the soil matrix, leveraging the strong contrast between the permittivity of water, air, and solid particles. Changes in permittivity are typically detected through variations in signal propagation velocity, resonant frequency, phase delay, or impedance, providing a sensitive means of estimating VWC and, when extended to complex permittivity, salinity effects [29, 122-130].

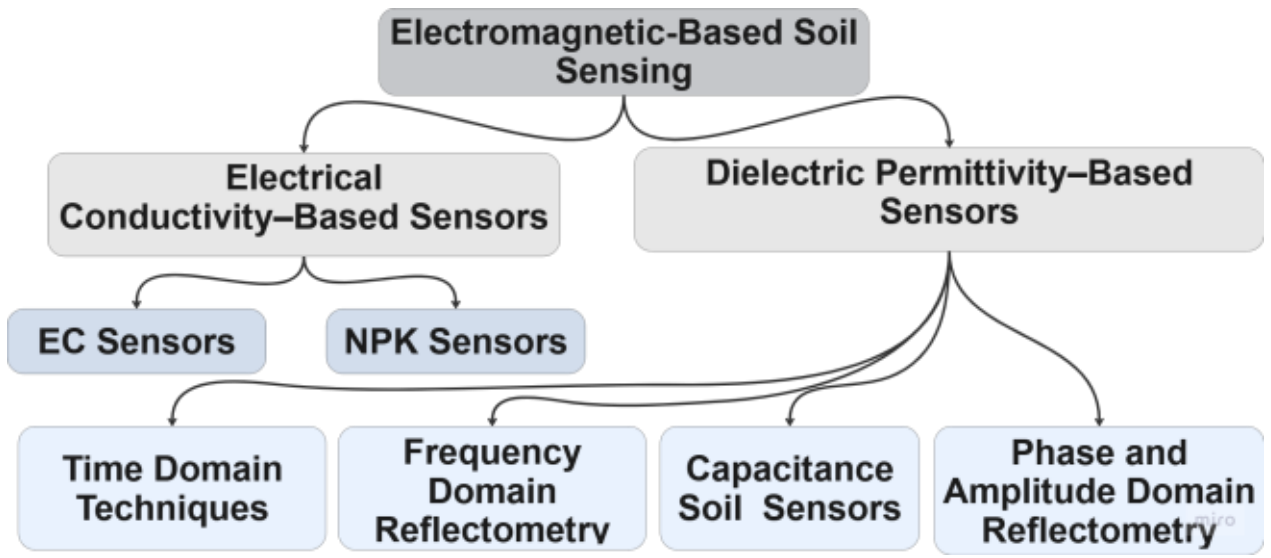

Fig. 12. Classification of electromagnetic soil sensors based on their sensing principles

These two sensing paradigms, conductivity-based and dielectric-based, differ in their excitation mechanisms, operating frequency ranges, and sensitivity to soil texture and temperature, yet they are fundamentally interconnected through the complex permittivity framework. At low frequencies, soil response is dominated by conductive processes and ionic transport, favouring EC-based measurements, whereas at higher frequencies dielectric polarisation mechanisms prevail, enabling moisture-sensitive permittivity sensing. As a result, sensor technologies have evolved along both pathways, with designs ranging from simple electrode probes and capacitance sensors to advanced time-domain, frequency-domain, and spectroscopic systems [44].

Although a large number of soil sensing concepts and experimental prototypes have been reported in recent studies [131] [132] [133] [134], many of these systems remain primarily at the laboratory or prototype stage due to technical complexity, high cost, and stringent calibration requirements, and have not progressed to large-scale industrial deployment. Nevertheless, this section focuses on sensing technologies that have reached a sufficient level of maturity for industrial deployment, such as sensors based on time-domain reflectometry (TDR) and probes based on EC, which are founded on dielectric and electromagnetic sensing approaches. In particular, it addresses the principal sensor technologies that utilise EC and dielectric permittivity to characterise soil properties. By outlining their operating principles and signal transduction mechanisms, this section establishes the foundation for a detailed discussion of EC-based and dielectric-based sensors, highlighting how different measurement strategies exploit specific frequency regimes and physical processes to extract reliable soil information.

### *A. Electrical Conductivity–Based Sensors (EC Sensors)*

EC sensors infer soil salinity and moisture-dependent ionic transport characteristics by measuring the ability of the soil to conduct electrical current under an externally applied field. Since ionic conduction in soils primarily occurs through the pore-water phase and the electrical double layer surrounding soil particles, EC is strongly influenced by the concentration of dissolved salts, soil moisture status, temperature, and soil texture. As a result, EC sensors provide a robust indirect indicator of total soluble salt content and have become widely employed in precision agriculture, irrigation management, and environmental monitoring applications. Conventional EC sensors typically employ electrode-based measurement architectures in which either a two-electrode or four-electrode configuration is inserted into the soil medium [135]. In simple two-electrode probes, an alternating voltage is applied across the electrodes and the resulting current is used to calculate bulk electrical resistance and conductivity. While compact and cost-effective, this configuration is vulnerable to electrode polarisation, contact resistance variability, and long-term electrochemical degradation. To mitigate these issues, four-electrode (quadrupole) arrangements separate current injection and voltage sensing electrodes, thereby significantly reducing polarisation effects and improving measurement linearity and accuracy, particularly in clay-rich or highly saline soils [135].

Beyond bulk salinity assessment, EC-based sensing platforms are increasingly used in advanced agricultural decision-support systems. In precision farming applications, spatial EC mapping assists in identifying salinity hotspots, managing fertiliser application, and supporting variable-rate irrigation strategies. In environmental monitoring, EC measurements support groundwater contamination assessment, salinity intrusion detection, and soil rehabilitation studies. More recent developments extend EC functionality toward nutrient-related sensing (e.g., NPK estimation). Fig. 13(a) illustrates the operating principle of a soil EC sensor. The probe typically consists of two metallic electrodes embedded in a waterproof, corrosion-resistant housing to enable long-term burial in soil. During operation, an alternating excitation voltage $V_{exc}$ is applied across the electrodes, generating an electric field within the surrounding soil matrix. The resulting current $I$ is measured, and the bulk soil conductivity is subsequently calculated using the sensor geometry and Ohmic relations, as shown in Equation (49) [96].

$$EC = \frac{I}{V_{exc}} \cdot K_g \tag{49}$$

where $K_g$ is the geometry factor determined by electrode spacing and shape. Use of AC excitation prevents electrolysis, minimises electrode polarization, and stabilises measurements under prolonged exposure to wet saline environments. Inside the soil, current is carried almost exclusively by dissolved ions in pore water rather than by the solid mineral skeleton.

Therefore, soils with higher salinity (greater ionic concentration) or higher water content exhibit lower electrical resistance and consequently higher measured EC. Conversely, dry soils or soils with low ionic concentration present high resistance. The AC field forces ions to oscillate between electrodes; the amplitude of this ionic displacement current is directly proportional to total soluble salt content [79] [91].

Modern EC sensors designed for long-term in-situ deployment integrate several engineering enhancements to ensure stability under harsh soil environments. These include corrosion-resistant electrode materials, sealing and encapsulation against moisture ingress, and electronic stabilisation techniques to prevent drift due to electrolysis (Fig. 13(b)). A specific subclass of conductivity-based soil sensors are the so-called NPK sensors, as shown in Fig. 13(c), which are widely marketed as nitrogen–phosphorus–potassium measurement devices. However, most commercially available NPK sensors do not directly quantify individual nutrient ions; instead, they infer nutrient status indirectly from bulk soil EC. Since dissolved fertiliser salts and nutrient ions such as $NO_3^-$, $K^+$, and $PO_4^{3-}$ derivatives contribute to the ionic concentration of the soil solution, increases in fertiliser application typically result in higher EC values [136]. Accordingly, NPK sensors employ EC as a proxy indicator of soil fertility, interpreting EC variations as indicators of nutrient availability. Through empirically calibrated algorithms, the measured EC values are then mapped to estimated concentrations of nitrogen (N), phosphorus (P), and potassium (K). Thus, while NPK sensors provide a rapid and practical assessment of soil nutrient status, their accuracy remains highly dependent on factors such as soil salinity, moisture conditions, and soil type [44].

## *B. Dielectric Permittivity–Based Sensors*

Dielectric-based soil moisture sensing technologies have become a fundamental component of modern precision agriculture and environmental monitoring. They enable non-destructive, in-situ, and real-time estimation of soil moisture, supporting optimized irrigation management, soil health assessment, and hydrological evaluation. These sensors exploit the strong dependence of bulk soil dielectric permittivity on VWC. Because liquid water exhibits a much higher dielectric constant ($\varepsilon_r \approx 80$ at room temperature) compared with soil minerals ($\varepsilon_r \approx 3$–$6$) and air ($\varepsilon_r \approx 1$), changes in soil moisture produce significant and measurable variations in the effective relative permittivity of the soil matrix. This pronounced dielectric contrast provides a powerful electromagnetic mechanism for moisture estimation and forms the basis of modern dielectric sensing technologies.

Although the boundaries between different dielectric soil moisture sensing methods are not always sharp, and some sensor architectures exhibit partial overlap in both operating principle and signal-processing approach, these techniques can nevertheless be usefully classified into four main families. In general, dielectric sensing methods measure either the time-dependent or frequency-dependent response of soil to an applied electromagnetic excitation.

Accordingly, dielectric permittivity–based soil moisture sensors can be broadly grouped according to the primary physical observable they interrogate: time-domain techniques (including TDR and TDT), which measure pulse travel time or transmission delay; frequency-domain reflectometry (FDR) sensors, which monitor resonant frequency shift, signal attenuation, and resonance quality factor, either separately or in combination; capacitance sensors, which estimate moisture from changes in capacitance, oscillator frequency, or charge/discharge time; and phase-difference/amplitude-ratio sensors, which infer dielectric properties from the phase and magnitude response of a continuous or reflected electromagnetic signal.

TDR-based sensors estimate soil permittivity by analyzing the propagation velocity and reflection characteristics of fast electromagnetic pulses along transmission lines embedded in the soil, offering high accuracy and relative immunity to salinity effects when operated at sufficiently high frequencies. Capacitive sensors, by contrast, are often regarded as a low-frequency subset of dielectric sensing techniques and infer soil moisture from changes in capacitance caused by variations in the effective permittivity of the surrounding soil.

These sensors are widely favored because of their simplicity, low cost, and ease of integration into portable platforms and wireless sensor networks. In contrast, frequency-domain sensors operate by monitoring variations in resonant frequency, attenuation, or quality factor of an electromagnetic structure coupled to the soil, thereby providing enhanced sensitivity to permittivity changes within specific frequency bands. More recently, an alternative approach has been proposed based on phase shift measurement and signal attenuation analysis rather than direct time-domain pulse evaluation. Unlike pulse-based techniques, this phase-difference/amplitude-ratio method uses continuous sinusoidal waves rather than transient pulses, offering a different route for extracting dielectric information and potentially providing advantages in compact and low-cost implementations. Although these four sensor categories differ in terms of operating frequency, hardware complexity, signal processing requirements, and sensitivity to interfering factors such as temperature and salinity, they are all fundamentally governed by the same dielectric interaction between electromagnetic fields and the soil–water–air mixture.

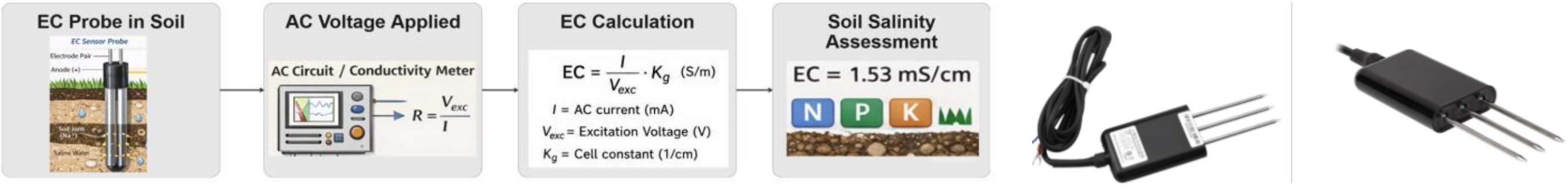

(a) (b) (c)

Fig. 13. Operating principle of a soil electrical conductivity (EC) sensor: (b) commercial soil EC (FST100-2006C) sensor for electrical conductivity measurement [137]; (c) soil NPK sensor (FST100-2006E) for agricultural soil nutrient monitoring [138].

### *1) Time Domain Techniques: TDR and TDT*

TDR and time domain transmission (TDT) form a single conceptual family of soil-moisture sensing techniques in which a fast-rise-time voltage step is launched along a waveguide inserted into the soil, and the soil's apparent dielectric permittivity is inferred directly from the travel time of that pulse through the soil-water-air mixture, rather than from an indirect frequency, capacitance, or amplitude measurement. Because travel time is tied directly to the propagation velocity of an electromagnetic wave, time-domain methods provide the most physically direct and, historically, the most accurate of the dielectric soil-moisture techniques [30] [139].

The main advantages of time-domain methods are their strong physical basis, good accuracy, and relative robustness against some low-frequency parasitic effects. At sufficiently high effective frequencies, they are less sensitive to salinity than many low-frequency capacitance sensors, although conductivity can still attenuate the signal and complicate waveform interpretation. Their main disadvantages are higher hardware complexity, greater power demand, and higher cost compared with simple oscillator-based sensors. Even so, TDR in particular remains one of the benchmark methods in soil moisture research, while TDT continues to attract interest as a compact transmission-based alternative for next-generation field instrumentation [36].

**Time Domain Reflectometry (TDR)**: is one of the most established and scientifically rigorous dielectric methods for soil moisture measurement. In TDR, a fast-rising electromagnetic pulse is launched along a transmission line probe inserted into soil, and the reflected waveform is analyzed to determine the apparent propagation velocity. Because propagation velocity depends on the dielectric permittivity of the surrounding soil, water content can be inferred from travel time. TDR is widely regarded as a benchmark method for in-situ soil water measurements [140].

TDR sensors represent the most theoretically rigorous and widely validated dielectric sensing technique for soil moisture measurement. TDR probes are usually constructed as parallel rods, coaxial structures, or specially shaped transmission lines. The rod length, spacing, and geometry influence the characteristic impedance and sensing volume. For ideal probe–cable matching, the TDR system should minimize impedance discontinuities unrelated to the soil, because such discontinuities complicate waveform interpretation. Short probes are useful for shallow profiling or laboratory cores, while longer probes integrate over a larger soil volume [30].

TDR probes are manufactured in several geometries, including two-rod (balanced, requiring a balun transformer), three-rod (the most common configuration, which is unbalanced and avoids the need for a balun), multi-rod or 'comb' arrays for averaging over larger soil volumes, and coaxial cells for laboratory use on extracted soil cores; probe length is typically 10 to 30 cm, with longer probes integrating over a larger soil volume but offering coarser depth resolution.

In a TDR system, a fast-rise-time electromagnetic pulse is launched along a waveguide or transmission line, typically consisting of parallel metal rods, embedded within the soil. The velocity of propagation of the pulse is determined by the effective dielectric permittivity of the surrounding medium and can be expressed as Equation (50) [107]:

$$v \approx \frac{c}{\sqrt{\varepsilon_{\text{eff}}}} \tag{50}$$

where $c$ is the speed of light in free space and $\varepsilon_r$ is the effective relative permittivity of the soil.

Given that the wave travels down and back along the probe before reflection is detected, the propagation velocity may be computed from the travel time $\Delta t$ and probe length $L$ as given in Equation (51) [30]:

$$v = \frac{2L}{\Delta t} \tag{51}$$

Combining the above relations yields the effective soil permittivity as shown in Equation (52) [25]:

$$\varepsilon_{\text{eff}} = (\frac{c\Delta t}{2L})^2 \tag{52}$$

By measuring the travel time of the reflected signal, TDR sensors provide a direct estimate of VWC with minimal dependence on soil-specific calibration under non-saline conditions. A key advantage of TDR lies in its reduced sensitivity to electrode–soil contact resistance and its relative immunity to sensor ageing and fouling. Furthermore, waveform attenuation and signal dispersion contain information related to soil EC. Fig. 14 illustrates the operating principle of TDR-based soil moisture sensing. Commercial TDR instrumentation spans a wide range, from general-purpose cable testers historically adapted from Tektronix metallic time-domain reflectometers to dedicated soil-science systems such as the Acclima TDR-315N [141] and the FieldScout TDR 350 [142], as shown in Fig. 14(b)-(c).

The major strengths of TDR include high accuracy, relatively strong physical grounding, simultaneous sensitivity to water content and conductivity, and broad acceptance in the research community. Despite these advantages, TDR systems are associated with several practical limitations. Because the propagation path along the probe is relatively short and electromagnetic waves travel at very high velocity, the resulting travel times are extremely small, typically in the nanosecond range. This necessitates high-bandwidth electronics, precise timing circuitry, and advanced signal processing to accurately resolve the delay and convert it into reliable permittivity and moisture estimates. Consequently, system cost, complexity, and power consumption are significantly increased, which may restrict deployment in low-cost or battery-powered platforms. Accurate installation is also critical; poor probe–soil contact, air gaps, or compaction disturbances can introduce substantial errors. Moreover, in saline or clay-rich soils, conductive losses and interfacial polarization attenuate and distort the reflected waveform, complicating the identification of reflection points and further reducing accuracy unless sophisticated inversion techniques and careful calibration are applied [54].

**Time Domain Transmission (TDT)**: is closely related to TDR but measures the transmitted rather than primarily the reflected signal. In a TDT sensor, the electromagnetic pulse or modulated signal propagates through a defined sensing path, and the dielectric property is inferred from one-way travel time, transmission delay, or phase accumulation. A simplified expression given by Equation (53):

$$K_a = \left(\frac{ct}{L}\right)^2 \tag{53}$$

where $L$ is the effective path length and $t$ is the one-way travel time. The exact relation depends on the geometry and effective field distribution, but the principle remains the same: higher permittivity leads to slower propagation. Because TDT avoids some of the reflection-analysis complexity of TDR, it can be implemented in more compact or simplified electronics.

From an instrumentation standpoint, TDT is often presented as a lower-complexity alternative to reflection-based systems. Because the signal path is defined directly between transmitter and receiver rather than through a single reflected echo, TDT probes can avoid the ambiguity associated with locating multiple reflection points along a cable-probe assembly; in practice this is implemented through a compact folded or balanced waveguide engineered so that only the first arriving transmitted pulse, rather than a full reflected waveform, needs to be timed, which both simplifies the receiver electronics and suppresses the influence of later multiple reflections caused by stones, roots, or air gaps along the probe.

This combination of simplicity and robustness makes TDT particularly attractive for integrated, stand-alone probes and embedded monitoring devices, where a full digitizing oscilloscope and waveform-analysis pipeline would be impractical. Despite these advantages, TDT remains considerably less standardized in soil science than TDR, and most reported implementations are custom research designs rather than widely adopted commercial platforms [143]. Two representative examples of research-oriented TDT sensors developed in recent studies are shown in Fig. 15(a)–(b).

### 2) *Capacitance-Based Soil Moisture Sensors*

Capacitance soil moisture sensors are among the oldest and most widely used electromagnetic (EM) methods for the indirect estimation of soil VWC. Their operating principle is based on the strong dependence of soil dielectric permittivity on VWC [144] [145] [38] [146] [147] [148] [38], such that the soil surrounding the probe serves as the dielectric medium between two electrodes acting as the plates of a capacitor. Under simplified assumptions, the equivalent capacitance of the sensor–soil system can be approximated using the classical parallel-plate capacitor model, according to Equation (54) [149] [34]:

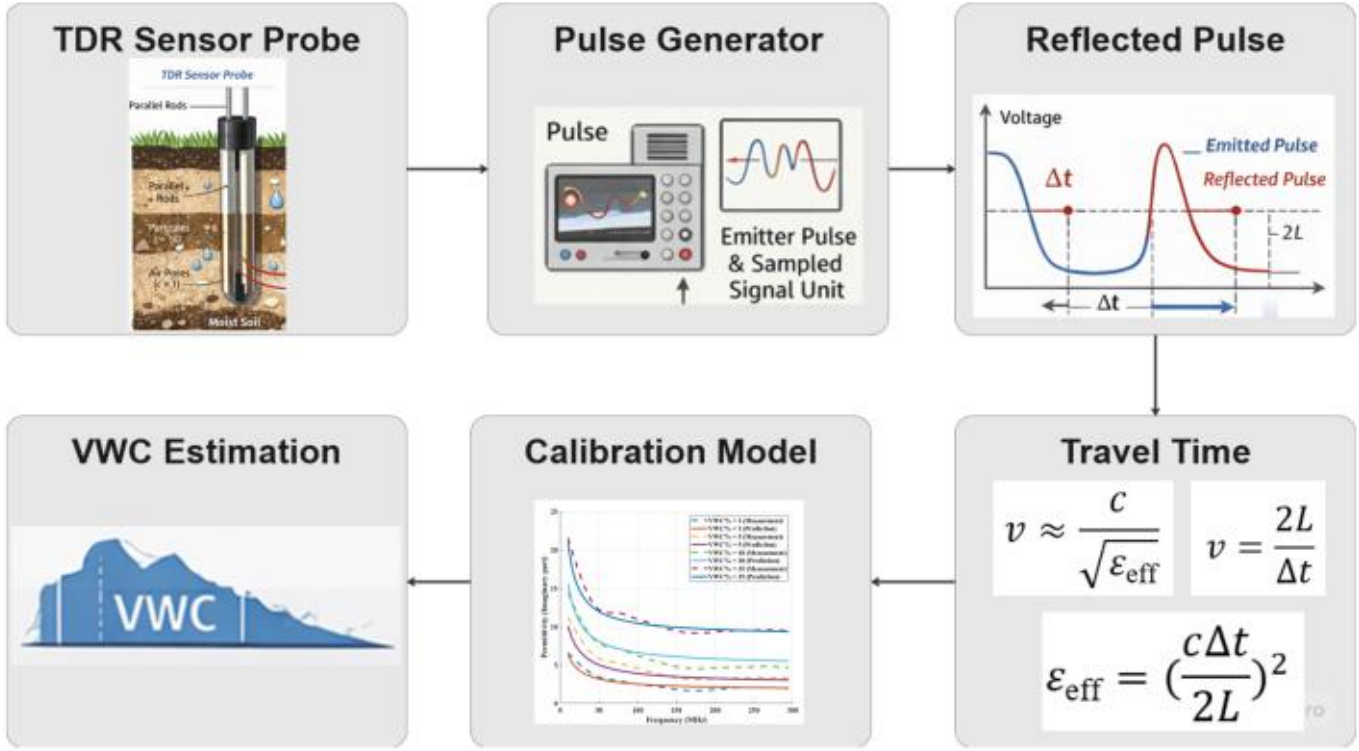

(a)

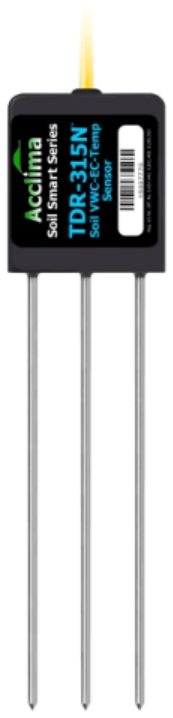

(b)

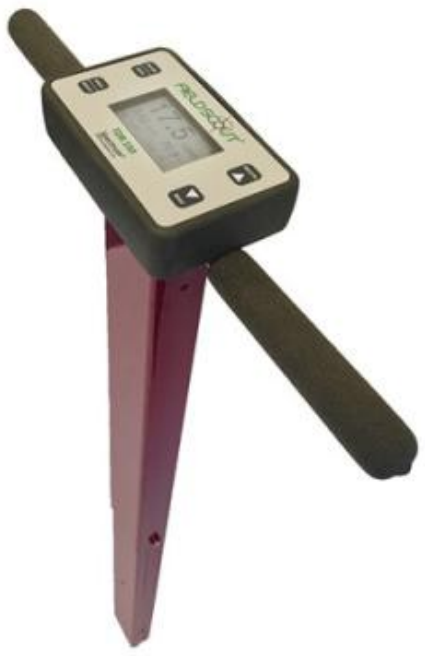

(c)

Fig. 14. (a) Operating principle of a TDR-based soil moisture sensing technology, with examples of commercial implementations: (b) Acclima TDR-315N [141] and (c) the FieldScout TDR 350 [142].

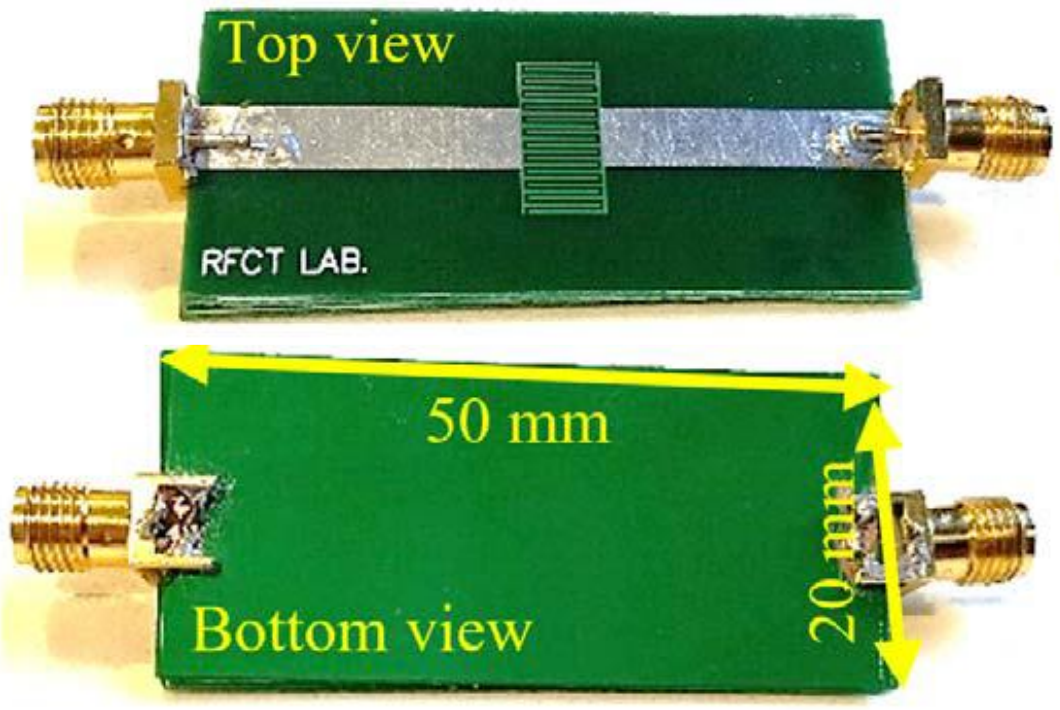

(a)

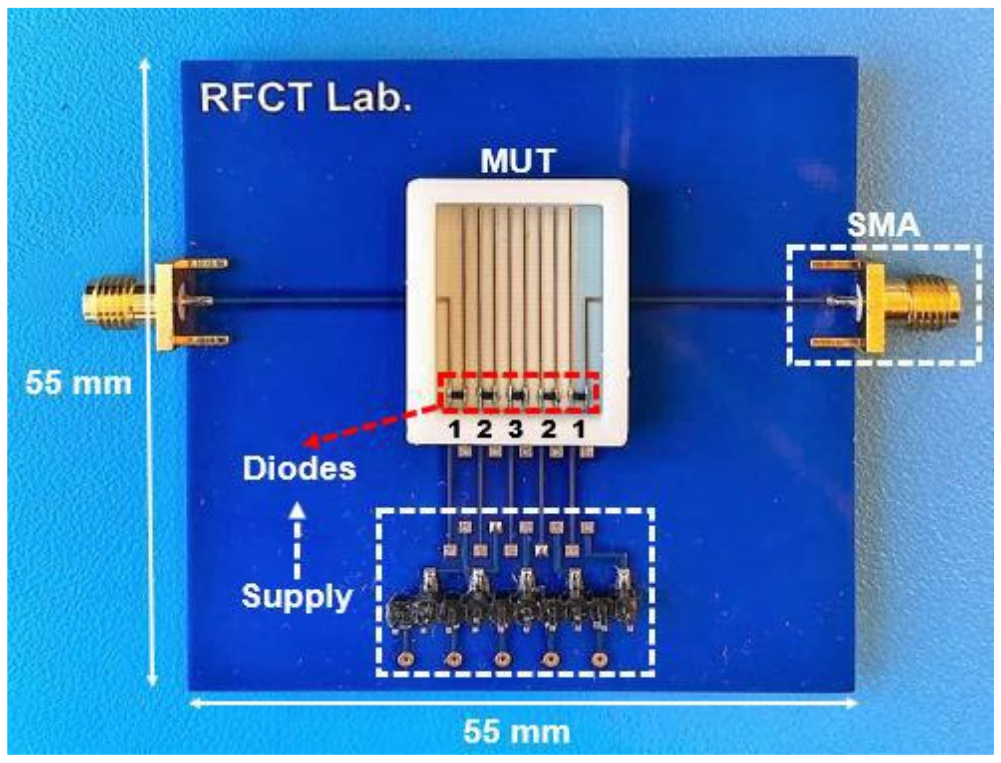

(b)

Fig. 15. Representative research prototypes of TDT (a) fabricated prototype of time domain transmissometry soil moisture sensor (TDT-SMS) [125] (b) prototype of the reconfigurable TDT phase-shifter sensor with integrated phase detector [36].

$$C = \varepsilon_0 \varepsilon_{\text{eff}} \frac{A}{d} \tag{54}$$

where $\varepsilon_0$ is the permittivity of free space, $\varepsilon_{\text{eff}}$ is the effective bulk dielectric permittivity of soil, $A$ is the electrode area, and $d$ is the electrode spacing. Because liquid water has a very high dielectric constant ($\varepsilon_r \approx 80$) compared with soil minerals ($\varepsilon_r \approx 3–6$) and air ($\varepsilon_r \approx 1$), increasing soil moisture significantly increases $\varepsilon_{\text{eff}}$ and, consequently, the measured capacitance. Real soil-moisture capacitance probes do not use simple plane-parallel plates immersed directly in soil; instead, two or more metallic electrodes (concentric rings around an access tube, flat pads on a flat probe body, or fork-shaped open rods) are arranged so that the soil itself forms the dielectric of a fringing-field capacitor that is electrically coupled into an oscillator circuit. Fig. 16(a) illustrates the operating principle of a capacitance-based soil moisture sensing technology, where changes in soil dielectric permittivity are inferred from variations in effective capacitance [39].

In practice, capacitance is not measured directly. Instead, the electrodes are integrated into an RC timing circuit, impedance-measurement network, or low-frequency excitation system, where an observable electrical parameter such as charge–discharge time constant, impedance magnitude, or phase shift is monitored [149]. For example, in RC-based designs, soil moisture modifies the time constant $\tau = RC$, while in AC-excitation systems, capacitance is inferred from the capacitive reactance $X_C = 1/\omega C$. The inferred capacitance is then used to recover $\varepsilon_{\text{eff}}$, which is subsequently mapped to VWC using empirical calibration curves or dielectric-mixing models. Thus, capacitance sensors primarily operate through the chain:

$$\text{Moisture} \rightarrow \varepsilon_{\text{eff}} \rightarrow C \rightarrow \text{Measured Electrical Quantity} \rightarrow C^{-1} \rightarrow \varepsilon_{\text{eff}} \rightarrow \theta.$$

Calibration is therefore central to capacitance sensing. Many commercial sensors provide factory calibration functions derived from representative mineral soils, but local recalibration frequently improves accuracy, particularly in soils that depart from these reference conditions. A common empirical model is a linear or polynomial relation between the raw sensor output, RAW, and VWC is given by in Equation (55):

$$\theta = a + b \times RAW + c \times RAW^2 \tag{55}$$

where $a, b$, and $c$ are sensor- and soil-specific coefficients typically obtained by regression against gravimetric or oven-dry reference measurements.

Capacitance-based sensors generally operate in the kHz to low-MHz frequency range. Their relatively simple electronics, low power consumption, compact form factor, and low fabrication cost have led to widespread adoption in precision agriculture, environmental monitoring, and wireless soil sensor networks (WSNs). Compared to high-bandwidth TDR systems and more complex resonant sensors, capacitance sensors offer a favourable balance between cost, simplicity, and measurement performance, enabling dense spatial deployment in field applications [132] [133].

Despite these advantages, sensor accuracy can be affected by several soil and environmental factors. Increased salinity enhances electrical conductivity and introduces dielectric losses, which may distort the effective capacitance and bias moisture estimates. Clay-rich soils introduce additional complexity, as bound water exhibits reduced permittivity and slower relaxation dynamics relative to free water, weakening the direct correlation between dielectric response and moisture. Temperature influences both permittivity and ionic mobility, while soil texture, porosity, and bulk density alter the sensing volume and the electric-field distribution around the probe [150].

The principal limitations of capacitance sensors are accordingly their relatively small and texture-sensitive sampling volume, sensitivity to air gaps and poor soil contact around the electrodes (which can produce large negative biases), drift with temperature, and a generally lower baseline accuracy than TDR. Recent research has therefore focused on hardware compensation, including electrode coatings, guard rings, and improved oscillator designs, as well as software-based calibration, including machine-learning regression models trained on temperature, electrical conductivity, and raw sensor output, to reduce these errors without increasing instrument cost [151].

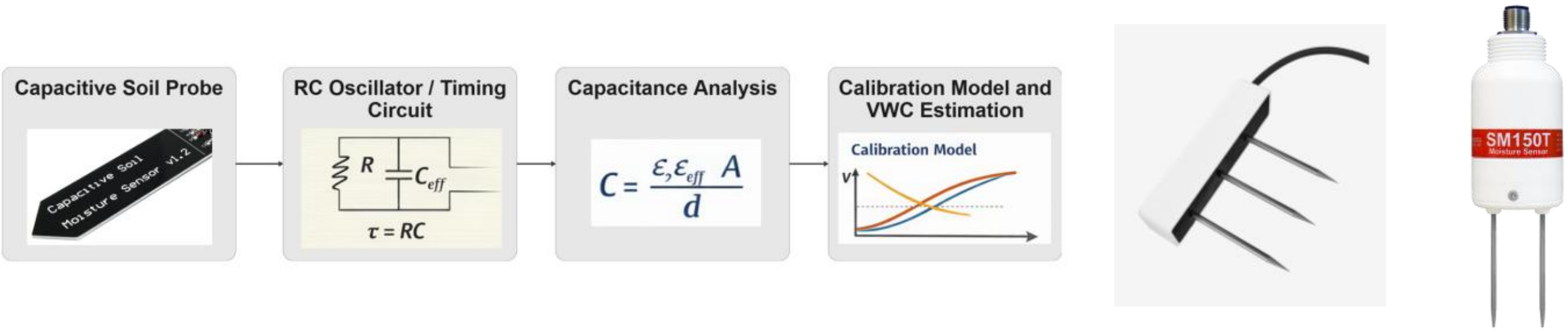

(a) (b) (c)

Fig. 16. Operating principles and commercial examples of capacitance-based soil moisture sensors: (a) measurement principle; (b) METER Group TEROS 12; (c) Delta-T Devices SM150T.

A correspondingly wide range of commercial instruments illustrates the fixed-frequency capacitance approach. The METER Group sensor family, including the EC-5 [152], GS3 [153], and TEROS 12 [120], all generate a fixed 70 MHz oscillating signal that charges the soil surrounding the probe's needles, with the resulting voltage or period output converted to VWC via factory or soil-specific calibration; the GS3 and TEROS 12 additionally report electrical conductivity and temperature from the same probe. Similar capacitance-based designs are also offered by Delta-T Devices (UK), including the SM150T [154], a compact dual-rod sensor with a simple 0–1 V differential analog output, as well as the PR2 Profile Probe [155], which uses multiple capacitance sensing elements arranged along an access tube to enable simultaneous multi-depth soil moisture measurements. The TEROS 12 and SM150T are shown in Fig. 16(b) and Fig. 16(c), respectively.

### *3) Frequency Domain Reflectometry (FDR) Sensors*

Frequency-domain dielectric sensors estimate soil moisture by interrogating the response of a soil-coupled electromagnetic structure in the frequency domain rather than the time domain. Instead of launching a fast pulse and measuring travel time, these sensors observe how the soil influences frequency-dependent quantities such as resonant frequency, impedance, attenuation, bandwidth, phase, or quality factor; because soil dielectric permittivity changes strongly with water content, the spectral behavior of the sensor shifts in a measurable way as the soil wets or dries. This family is commonly grouped under FDR, although the term is sometimes used broadly enough to include several distinct resonant or impedance-based architectures [156]. Historically, FDR overlaps with capacitance sensing because many practical probes convert a soil-dependent capacitance into an oscillation frequency; in a stricter sense, however, FDR is better reserved for sensors in which the soil-loaded probe forms part of a resonant or frequency-selective electromagnetic network and moisture is inferred from spectral behavior, either by sweeping a band of frequencies to locate a resonance feature or by tracking the shift of a fixed oscillator, rather than from a static capacitance estimate alone. This distinction is useful here because it separates simple capacitive readout from explicitly frequency-domain interrogation [156].

The fundamental resonant frequency of an ideal LC structure is given by Equation (56) [29]:

$$f = \frac{1}{2\pi\sqrt{LC}} \tag{56}$$

where $L$ is the inductance and $C$ is the effective capacitance determined by the complex dielectric permittivity of the surrounding soil. As soil moisture increases, the effective dielectric permittivity $\varepsilon_{\text{eff}}$ increases due to the high permittivity of liquid water compared with soil minerals and air. This increase in $\varepsilon_{\text{eff}}$ leads to a corresponding increase in the equivalent capacitance $C$, which in turn decreases the resonant frequency. Thus, the primary measured quantity in resonant sensors is frequency, not capacitance. The observed frequency shift is subsequently mapped to soil permittivity and finally converted to VWC through empirical calibration, analytical perturbation models, or dielectric-mixing formulations.

In addition to resonant frequency shift, attenuation is another useful frequency-domain observable. As the soil becomes wetter or more conductive, the electromagnetic field may experience stronger losses, reducing the amplitude of the transmitted or reflected response. In some sensor designs, attenuation itself is used as a moisture-sensitive parameter, while in others it is treated as an auxiliary quantity for compensating conductivity effects. The challenge is that attenuation is not uniquely determined by water content; it also depends on salinity, temperature, and probe geometry. For this reason, attenuation-based estimates generally require more careful interpretation than frequency-shift-based estimates.

A related parameter is the quality factor, $Q$, which describes the sharpness of the resonance. For a resonant structure, $Q$ is commonly defined as Equation (57):

$$Q = \frac{f_0}{\Delta f} \tag{57}$$

where $\Delta f$ is the resonance bandwidth at a specified amplitude criterion. A high-$Q$ resonator has a sharp, narrow resonance, whereas a low-$Q$ resonator has a broad response. As dielectric and conductive losses increase in wetter or saltier soil, the resonance often broadens and $Q$ decreases. Monitoring both $f_0$ and $Q$ can therefore improve the interpretation of sensor output by separating moisture-induced capacitance changes from loss-related damping. This effect becomes particularly pronounced at microwave frequencies, where liquid water exhibits strong dielectric dispersion and significant losses: the combination of frequency shift, attenuation, and Q-factor degradation provides richer dielectric information than any single observable alone, and has been used to help distinguish the contributions of free water, bound water, and ionic conduction to the overall soil dielectric response [157].

A wide variety of resonant structures has been employed in soil moisture sensing, including LC resonators, microstrip and ring resonators, substrate-integrated waveguides, cavity resonators, split-ring metamaterial structures, and planar patch-based microwave configurations. These platforms typically operate from hundreds of kilohertz to several gigahertz. The higher operational frequency enhances sensitivity to subtle dielectric variations and allows some degree of control over electromagnetic field penetration depth, enabling localized and depth-selective soil interrogation. Furthermore, depending on the sensor geometry, both near-field and quasi-contact configurations can be realized, enabling minimally intrusive or potentially non-invasive sensing modalities [29].

Despite these advantages, resonant soil moisture sensors face notable practical challenges. Their performance can be affected by conductive losses and dielectric dispersion in saline and clay-rich soils, particularly at higher frequencies. Mechanical tolerances, temperature drift, and environmental variability may alter resonant characteristics, requiring sophisticated calibration and compensation strategies. Additionally, microwave resonant sensors generally involve greater circuit complexity, require RF engineering expertise, and may depend on vector network analysers or high-frequency transceivers, leading to increased cost and power consumption. Although recent advances in compact RF front ends and low-cost microwave electronics are progressively mitigating these constraints, further technological refinement is needed for widespread field deployment and large-scale agricultural adoption.

Most frequency-domain reflectometry (FDR) sensors reported in the literature remain at the research and prototype stage [29] [158] [37] [159] [160] [151], and only a limited number of designs have reached full commercial maturity. In practice, the commercially successful examples are concentrated almost entirely at the simpler, frequency-shift-only end of the spectrum, whereas more advanced multi-observable architectures that simultaneously resolve attenuation or quality factor alongside resonant frequency remain largely confined to research laboratories rather than established product lines. Among the few well-established commercial examples are the Sentek EnviroSCAN [161] and Diviner 2000 [162] (Sentek Pty Ltd). Both instruments report a count proportional to the resonant frequency of the soil-loaded sensor circuit, scaled to a dimensionless Scaled Frequency (SF) value; the EnviroSCAN provides continuous multi-depth profiling through a fixed array of ring sensors installed along an access tube, while the Diviner 2000 offers a lower-cost handheld alternative that is manually lowered through the same type of access tube. Fig. 17(a) shows the operating principle of a microwave resonant-based soil moisture sensing technology; a research-grade example is illustrated in Fig. 17(b), and the Sentek Diviner 2000 is shown in Fig. 17(c).

### *4) Phase and Amplitude Domain Reflectometry (PDR / ADR)*

Phase-difference and amplitude-ratio methods represent a distinct class of dielectric soil moisture sensors that estimate VWC and electrical conductivity by analysing the relative phase shift and amplitude attenuation of continuous electromagnetic signals interacting with the soil. Unlike TDR and TDT, which rely on analysing fast transient pulses, and unlike simple capacitance sensors that measure quasi-static electrical response, phase- and amplitude-based sensors use continuous sinusoidal excitation to interrogate the soil's complex dielectric behaviour. This approach exploits the fact that the soil dielectric permittivity and loss tangent are both frequency-dependent, and that a continuous wave propagating through or coupled to the soil will undergo measurable phase delay and amplitude reduction that directly reflect these properties.

The fundamental principle can be understood by considering a sinusoidal signal of angular frequency $\omega$ propagating along or through a soil-coupled sensing structure of effective length $L$. In a lossy dielectric medium such as moist soil, the complex propagation constant given by in Equation (58):

$$\gamma = \alpha + j\beta, \tag{58}$$

where $\alpha$ is the attenuation constant (controlling amplitude decay) and $\beta$ is the phase constant (controlling phase progression). The voltage at distance $L$ can therefore be written as in Equation (59):

$$V(L) = V_0 e^{-\gamma L} = V_0 e^{-\alpha L} e^{-j\beta L}, \tag{59}$$

From this expression, two key observables emerge: the amplitude ratio and phase difference between input and output, given by Equations (60) and (61), respectively:

$$\frac{| V(L) |}{| V_0 |} = e^{-\alpha L}, \tag{60}$$

$$\Delta\phi = \beta L. \tag{61}$$

These two quantities contain complementary information about the soil: phase shift is primarily determined by the real part of the effective permittivity (energy storage), while amplitude attenuation is strongly influenced by the imaginary part (dielectric and conductive losses). By measuring both simultaneously, the sensor can in principle separate moisture-related dielectric changes from salinity- and clay-related conductive effects.

In the low-loss approximation, the phase constant is related to the effective permittivity by Equation (62):

$$\beta \approx \frac{\omega}{c} \sqrt{\varepsilon_{\mathrm{eff}}}, \tag{62}$$

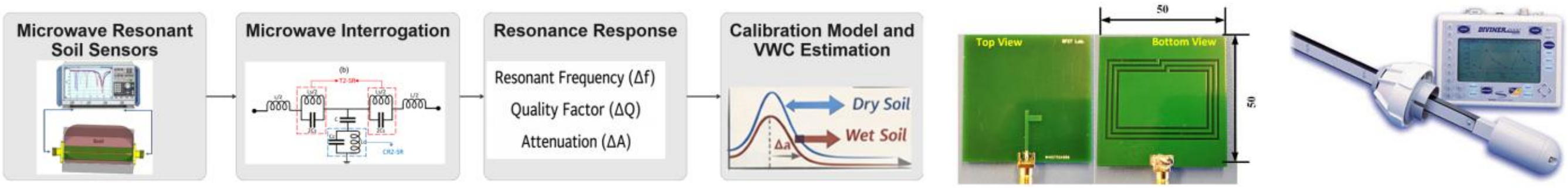

(a) (b) (c)

Fig. 17. FDR-based soil moisture sensing: (a) operating principle of microwave resonant-based sensing; (b) research-grade resonant sensor example [119]; (c) Sentek Diviner 2000.

where $c$ is the speed of light in vacuum and $\varepsilon_{\mathrm{eff}}$ is the effective relative permittivity of the soil. Substituting Equation (62) into Equation (61) yields Equation (63):

$$\Delta\phi \approx \frac{\omega L}{c}\sqrt{\varepsilon_{\mathrm{eff}}}. \tag{63}$$

Because soil water content strongly influences $\varepsilon_{\mathrm{eff}}$ (water has a relative permittivity around 80, compared to ~ 3–5 for minerals and ~1 for air), an increase in VWC produces a measurable increase in phase delay. This relationship forms the foundation of phase-based dielectric moisture sensing.

A critical design consideration is the maximum allowable phase shift at the highest expected VWC. If the accumulated phase exceeds 180° (or π radians), the measurement may suffer from phase ambiguity or wrapping, in which the detector cannot uniquely determine whether the phase is, for example, 190° or −170°. To avoid this problem, the sensor operating frequency and probe length must be chosen such that

$$\Delta\varphi_{max} < \pi \text{ (or } 180°). \tag{64}$$

This constraint can be rewritten in terms of wavelength. Since $\beta = \frac{2\pi}{\lambda_{\mathrm{eff}}}$, where $\lambda_{\mathrm{eff}}$ is the effective wavelength in the soil, the phase shift is given by Equation (65):

$$\Delta\phi = \frac{2\pi L}{\lambda_{\mathrm{eff}}}. \tag{65}$$

For saturated soil, $\lambda_{\mathrm{eff}}$ is much shorter than in air due to high permittivity, so the physical probe length (L) and excitation frequency must be selected to keep $\Delta\varphi$ below π at saturation. This is a key difference from TDR, which does not face the same wrapping issue because it measures absolute travel time rather than sinusoidal phase.

The use of continuous-wave excitation rather than pulsed signals offers several advantages, particularly in dispersive media such as soil. Soil dielectric properties vary with frequency, meaning that different spectral components of a pulse propagate at different velocities. This dispersion can distort the rising and falling edges of the pulse, complicating accurate detection of reflection or transmission timing. In heterogeneous soils with variable moisture or mixed texture, dispersion effects can become severe, reducing the reliability of pulse-based methods. In contrast, a continuous sinusoid is spectrally narrow, it contains energy at only one frequency, so it does not suffer from pulse distortion. The phase and amplitude of the received signal remain well defined even in dispersive or lossy environments, making continuous-wave methods inherently more robust in complex soil conditions.

Furthermore, continuous-wave sensors do not require the high-speed pulse generators, fast sampling oscilloscopes, or complex waveform analysers that are essential in classical TDR systems. Instead, they can use relatively simple RF phase detectors, amplitude comparators, or lock-in amplifiers to measure phase shift and amplitude ratio at one or more discrete frequencies. This significantly reduces hardware complexity, power consumption, and cost, making phase/amplitude sensors particularly attractive for compact, battery-powered, and wireless field instrumentation. For smart agriculture and Internet-of-Things deployments, these advantages are critical.

Two soil sensors [54] [55] based on phase difference and amplitude ratio measurement are illustrated in Fig. 18. It is worth noting that, owing to the relative simplicity of phase-measurement circuitry, several frequencies can be sampled simultaneously, and the final moisture estimate is derived from the combined phase difference and amplitude ratio across a vector of frequencies rather than from a single-frequency reading. This multi-frequency approach offers several practical advantages: at higher frequencies within the vector, the accumulated phase shift for a given probe length is larger, improving sensitivity to small dielectric changes, while at lower frequencies penetration depth is greater and conductive effects are less dominant. By combining information across the frequency vector, the sensor can adaptively weight contributions from different parts of the spectrum, enhancing robustness across a range of soil types and moisture levels. Furthermore, outliers or noise at individual frequencies can be identified and filtered, improving overall data quality and measurement redundancy.

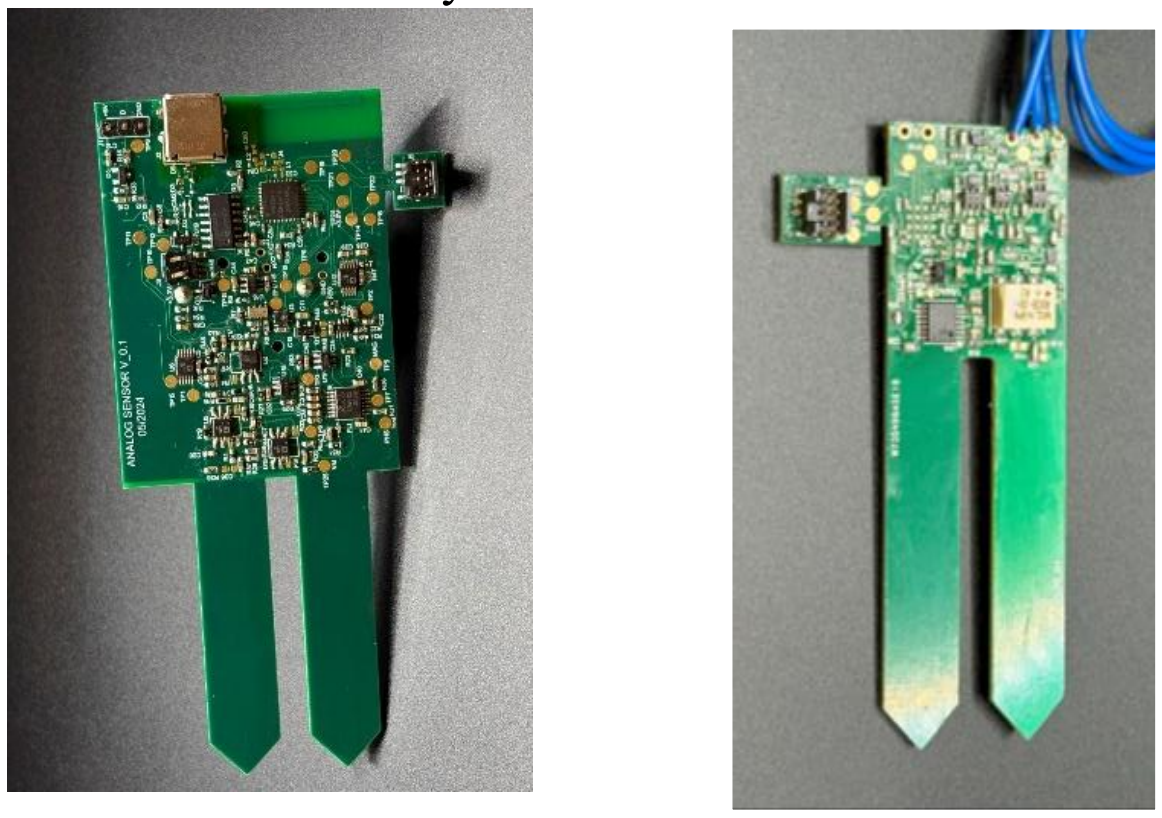

(a) (b)

Fig. 18. Research-grade soil moisture sensors based on phase difference and amplitude ratio measurement: (a) multi-band accurate soil sensor for simultaneous moisture and salinity measurement [54], (b) multiband moisture and salinity sensor (MMSS) [55].

# VII. FUTURE RESEARCH DIRECTIONS

Although existing soil moisture and salinity sensing technologies have reached a relatively mature stage for commercial applications, several research directions remain open for significantly improving accuracy, robustness, and scalability in complex field environments. Future work is expected to move toward integrated hybrid sensing platforms, multi-frequency dielectric interrogation, advanced data-driven modelling, and highly energy-efficient hardware suitable for dense wireless sensor networks [163]. Fig. 19 presents a conceptual roadmap for the future development of soil sensing technologies, highlighting key research directions including hybrid dielectric–conductivity sensing, multi-frequency dielectric measurements, advanced data modelling and machine learning approaches, and the development of low-power, miniaturised, and network-enabled sensing platforms for large-scale field deployment.

## *A. Hybrid Dielectric and Conductivity- Sensing*

A primary and natural avenue for future research is the tighter integration of dielectric (permittivity-based) and electrical conductivity (EC-based) measurements within a unified sensing framework. At present, most commercial systems treat these modalities independently: dielectric sensors are employed to estimate VWC, while separate EC sensors are used to assess salinity. However, the underlying physical mechanisms governing moisture and salinity are strongly coupled, and each sensing modality is inherently influenced by both water content and ionic concentration. Therefore, future sensing architectures should be conceived from the outset to jointly acquire and interpret both responses.

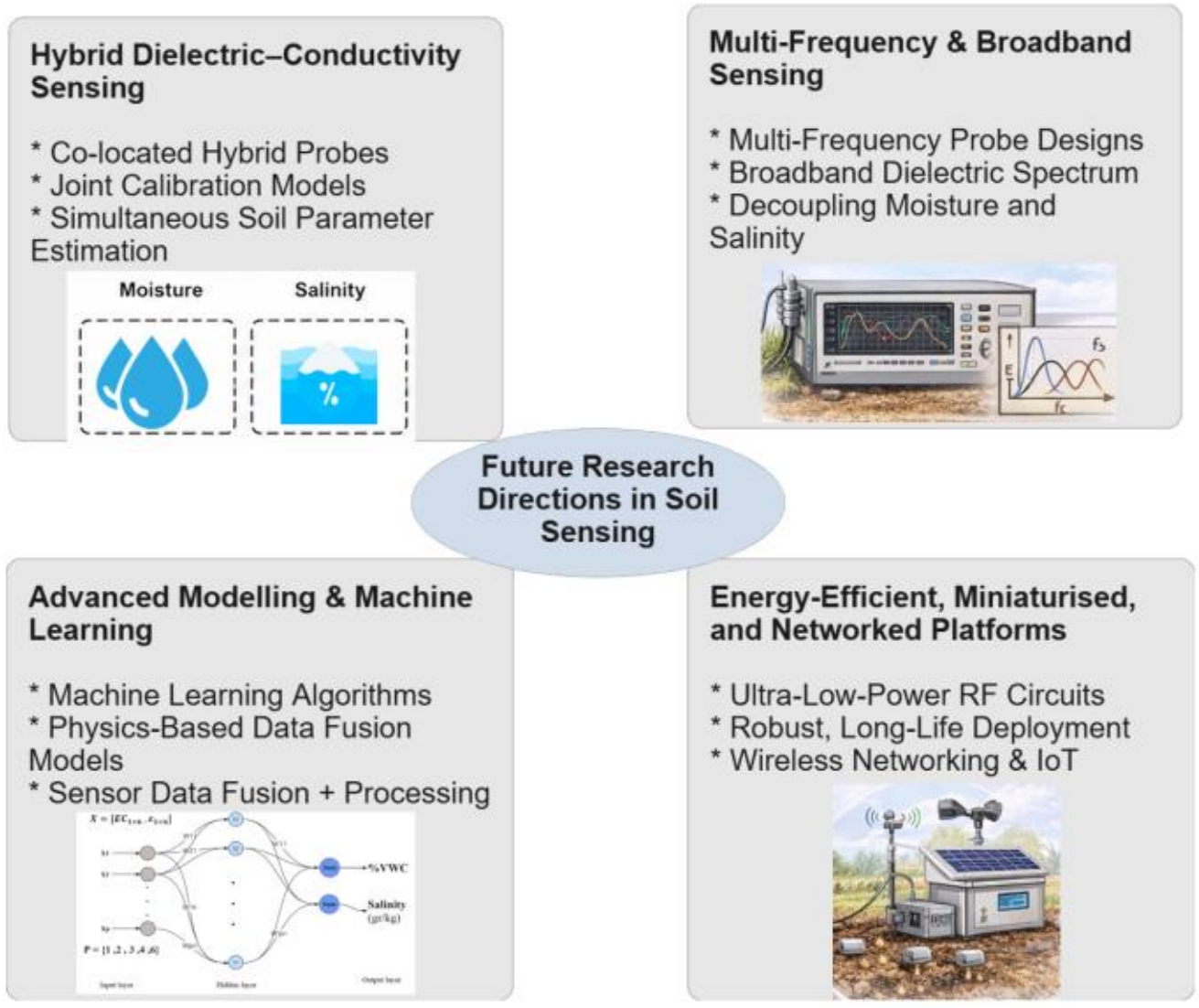

Fig. 19. Conceptual roadmap of future soil sensing technologies, illustrating four key directions: hybrid dielectric–conductivity sensing, multi-frequency dielectric measurement, advanced data modelling and machine learning, and development of low-power, miniaturised, and network-enabled sensing platforms for large-scale field deployment.

Conventional EC sensors are highly sensitive to salinity yet exhibit strong dependence on soil moisture, while dielectric sensors primarily respond to VWC but are also affected by salinity-induced conductive losses and dispersion phenomena. Hybrid systems that integrate these modalities within a single probe or shared measurement framework can significantly enhance parameter separability by enabling simultaneous, co-registered measurements of dielectric and conductive behaviour.

One promising direction is the development of co-located hybrid probes, in which a single physical structure (e.g., multi-electrode array or planar resonant platform) supports dual-mode operation. High-frequency excitation may be used to derive effective permittivity, while low-frequency or quasi-DC excitation through the same or adjacent electrodes provides bulk EC. Such designs would reduce sensor footprint, improve spatial alignment of measurements, and simplify deployment. At the electronics level, shared front-end hardware and multiplexed excitation schemes could further minimise cost and enable synchronous acquisition, which is critical for robust multi-parameter inversion.

Beyond hardware integration, there is substantial need for new calibration frameworks and inversion algorithms that treat permittivity, EC, temperature, and potentially bulk density as coupled state variables rather than independent quantities. Instead of relying on separate empirical curves for VWC and EC, next-generation models should explicitly describe how moisture dynamics influence conductive pathways and how salinity and ionic strength modify dielectric losses. Fundamentally, an essential research question is to quantitatively determine how much of the observed dielectric change is attributable to moisture versus salinity, and conversely, how much of the EC response is governed by moisture versus salt concentration. Developing physically consistent, coupled models capable of simultaneously predicting soil moisture and salinity from joint dielectric–conductivity measurements represents a key future direction for advancing soil sensing technology.

## *B. Multi-Frequency and Broadband Electromagnetic Interrogation*

A second major research direction is to move beyond single-frequency or narrow-band operation toward multi-frequency or broadband electromagnetic sensing. Most current soil sensors operate at a single excitation frequency to obtain raw dielectric data. However, soil–water systems exhibit inherently frequency-dependent behaviour due to different polarisation and conduction mechanisms. At low frequencies, ionic conduction and interfacial polarisation dominate; in the mid-frequency range, the dipolar relaxation of free water becomes significant; and at higher microwave frequencies, bound-water effects and microstructural influences become more pronounced. Capturing this dispersive response provides a much richer “electromagnetic fingerprint” of the soil compared with a single permittivity value at one frequency.

Future work may therefore explore compact multi-frequency architectures in which the sensor either sweeps a set of carefully selected frequencies or operates simultaneously at a small number of discrete bands. One approach is the development of reconfigurable oscillators or resonators (e.g., employing varactors or switchable elements), enabling a single physical probe to measure dielectric response at multiple frequencies without relying on bulky instrumentation such as vector network analyzers. Another promising pathway is the design of multi-resonant structures (such as nested rings or metamaterial unit cells), whose multiple resonances naturally probe the spectrum at different points. These strategies enable extraction of frequency-dependent parameters such as relaxation times, facilitate separation between bound and free water contributions, and improve robustness under high salinity or high clay content.

Transitioning to multi-frequency sensing will significantly enrich the available primary data for soil moisture estimation, but it also introduces new modelling and algorithmic challenges. Traditional calibration approaches based on simple polynomial relationships between a single measured variable and VWC are unlikely to exploit the full informational content of multi-frequency datasets. Future research should therefore focus on:

- Identifying optimal frequency sets that maximise sensitivity to moisture while minimising confounding effects of salinity and temperature.
- Developing dielectric mixing and dispersion models that can be efficiently fitted to limited multi-frequency in-situ measurements.
- Investigating compressed sensing and dimensionality-reduction techniques to represent broadband soil response using a small number of physically meaningful parameters.

Successfully addressing these challenges will transform multi-frequency dielectric sensing from a laboratory concept into a practical, field-ready technology for agricultural, hydrological, and environmental monitoring.

## *C. Advanced Modelling, Machine Learning, and Data Fusion*

As soil sensors evolve toward hybrid and multi-frequency designs, the resulting measurement space becomes increasingly high-dimensional and highly nonlinear. Classical calibration approaches (e.g., simple linear regressions or low-order polynomial fits) may no longer be sufficient to capture the complex relationships between measured electromagnetic responses and underlying soil properties. Therefore, a third major research direction involves adopting advanced modelling frameworks and machine learning (ML) techniques for sensor data interpretation.

Machine learning approaches can be exploited at multiple levels. At the most fundamental level, as the dimensionality of raw feature vectors increases, traditional parametric models become inadequate, and a shift toward non-parametric and data-driven methods becomes necessary [44]. Supervised regression techniques such as random forests, gradient-boosted trees, Gaussian processes, and neural networks can directly map sensor outputs (e.g., frequency shift, amplitude, phase, EC, temperature) to VWC and salinity using training data obtained from controlled laboratory or field experiments [164]. More advanced strategies include physics-informed machine learning, where dielectric mixing relations or Maxwell-based soil models are embedded into the network architecture or loss function. This approach can reduce calibration data requirements, improve interpretability, and enhance robustness when extrapolating to previously unseen soil types. Another promising direction is transfer learning and domain adaptation, enabling models trained in one soil type or geographic region to be efficiently adapted to another using only limited additional calibration data [165]. A parallel and equally important requirement is computational practicality. While ML models must be accurate and able to fuse multi-source information, they should also remain computationally efficient enough to be implemented on low-power embedded platforms and microcontrollers commonly used in agricultural sensing systems [55].

Beyond single-sensor intelligence, future systems are likely to rely on multi-sensor and multi-source data fusion, combining in-situ soil probe measurements with auxiliary information from weather stations, remote sensing platforms (e.g., satellite or UAV-based soil moisture indices), and hydrological models. Machine learning frameworks are well suited to integrate such heterogeneous data sources, enabling more reliable estimation, uncertainty quantification, and potentially early-warning indicators for salinity increase or water stress [166].

## *D. Energy-Efficient, Miniaturised, and Networked Sensor Platforms*

Finally, for any of the advanced sensing concepts above to be adopted widely, energy efficiency and practicality of deployment must be central design goals. Many agricultural and environmental applications require large numbers of sensors distributed over wide areas and operating autonomously for months or years from small batteries or energy-harvesting units [32] [167]. Future work should therefore prioritise low-power circuit design, efficient communication protocols, and intelligent on-node processing [168].

On the hardware side, research is needed into ultra-low-power RF and analog front-ends, duty-cycled excitation schemes, and dynamic power management strategies that adapt the measurement frequency and duration based on the required temporal resolution. For example, sensors could operate at a very low sampling rate under stable conditions and increase sampling only when rapid changes are detected (e.g., during irrigation or rainfall events). Edge computing techniques can reduce communication energy by performing local pre-processing, feature extraction, or even partial ML inference on the sensor node, transmitting only compressed or high-level information to a gateway [55] [37].

At the network and system level, energy-efficient communication standards (e.g., LoRaWAN, NB-IoT, or custom sub-GHz protocols) need to be optimised for the specific characteristics of soil sensing data, which typically consists of small packets but long lifetimes [169] [163]. Cross-layer design approaches that jointly consider sensing, computation, and communication are critical for maximising operational lifetime in soil sensor networks.

A key challenge lies in balancing measurement accuracy, temporal resolution, and energy consumption to meet the requirements of diverse agricultural use cases. The integration of energy-harvesting mechanisms, such as radio frequency, solar, vibration-based, or thermoelectric sources, offers a promising pathway to extend sensor lifetime, provided that robustness and cost constraints are not compromised. In addition, coordinated adaptive sensing and communication schedules across distributed probe networks can enable spatially dense monitoring while operating within a shared energy budget. Progress in these areas will facilitate the deployment of long-lived, high-density soil sensor networks capable of continuously monitoring moisture and salinity at field scale, thereby translating advanced measurement principles into practical decision-support tools.

## VIII. Conclusion

This review has provided a comprehensive assessment of electromagnetic measurement approaches for soil moisture and salinity estimation based on dielectric permittivity and electrical conductivity. The analysis has highlighted the fundamental relationship between soil electrical properties, including dielectric permittivity and electrical conductivity, and their governing physical mechanisms. By systematically investigating frequency-dependent soil electrical responses through spectroscopy-based measurements, this review has demonstrated the potential of dielectric spectroscopy and conductivity measurements for extracting valuable soil information from electromagnetic responses. Existing empirical, semi-physical, and physics-based models for soil moisture and salinity estimation have been critically evaluated in terms of their measurement principles, calibration requirements, accuracy, and applicability under different soil conditions. Furthermore, the effects of temperature on dielectric and conductive responses have been examined, emphasizing the importance of temperature compensation and calibration strategies for improving measurement reliability.

From an instrumentation and measurement perspective, this review has highlighted the close relationship between electromagnetic theory, soil electrical properties, and practical sensor development. Various sensing architectures, including capacitive, conductivity-based, resonant, time-domain, and frequency-domain approaches, have been analysed with respect to their sensing mechanisms, signal acquisition strategies, implementation complexity, and field deployment challenges. These analyses demonstrate that reliable soil characterization requires an integrated consideration of sensor design, measurement methodology, calibration procedures, and data processing techniques.

Finally, key research gaps and future directions have been identified in four major areas: the development of hybrid sensing approaches that simultaneously exploit dielectric permittivity and electrical conductivity; the adoption of multi-frequency and spectroscopic measurement techniques; the integration of advanced data-driven and machine-learning models for improved estimation accuracy; and the development of low-power sensing platforms suitable for long-term and large-scale field deployment. Progress in these areas is expected to enable more accurate, robust, and scalable electromagnetic soil sensing systems, supporting precision agriculture, sustainable water management, and environmental monitoring applications.

## IX. Acknowledgment

This research was supported by the Food Agility Cooperative Research Centre (CRC) Ltd in partnership with NTT Group and the University of Technology Sydney (UTS). The CRC is funded under the Commonwealth Government CRC Program which supports industry-led collaborations between industry, researchers, and the community. The project ‘Sustainable Sensing, Enhanced Connectivity, and Data Analytics for Precision Urban and Rural Agriculture' project was conducted at the RF and Communication Technologies (RFCT) research laboratory at UTS.